\documentclass[twocolumn,floatfix,amsmath,amssymb,superscriptaddress,nofootinbib,longbibliography]{revtex4-2}

\usepackage{lipsum}
\usepackage{verbatim}
\usepackage[colorlinks=true,linkcolor=blue,citecolor=blue]{hyperref}
\usepackage[utf8]{inputenc}
\usepackage[T1]{fontenc}

\usepackage{bm}
\usepackage{array}
\usepackage{mathtools}
\usepackage[mathscr]{euscript}
\usepackage{parskip}
\usepackage{dsfont}

\usepackage{physics}
\usepackage{algorithmic}
\usepackage{algorithm}
\usepackage{siunitx}

\usepackage{graphicx}
\usepackage{tikz}
\usepackage{pgfplots}
\usepackage[caption=false]{subfig}

\usepackage{tabularx}
\usepackage{booktabs}
\usepackage{float}

\usepgfplotslibrary{external} 
\definecolor{bdiv1-08}{HTML}{7375be}
\usepackage{makerobust}
\newcommand{\makeauthor}[2]{\newcommand{#1}[1]{{%
  \protect%
  \color{#2}{%
    \bfseries%
    \begingroup\escapechar=-1\edef\x{\endgroup\string#1}\x:%
  }\itshape{} ##1}}%
  \MakeRobustCommand#1}
  
\makeauthor{\jw}{bdiv1-08}

\begin{document}
	
\title{Non-Hermitian Percolation}
	\author{Jun Wei Tan}
	\affiliation{Department of Physics, National University of Singapore, Singapore 117551,  Singapore}
    \affiliation{Institut für Theoretische Physik und Astrophysik and Würzburg-Dresden Cluster of Excellence ctd.qmat, Universität Würzburg, 97074 Würzburg, Germany}
    \author{Russell Yang}
	\affiliation{Department of Physics, National University of Singapore, Singapore 117551,  Singapore}
	\author{Ching Hua Lee}  \email{phylch@nus.edu.sg}
	\affiliation{Department of Physics, National University of Singapore, Singapore 117551,  Singapore}

\begin{abstract}
Disorder is unavoidable in any real system, and understanding its effects has shaped much of modern lattice physics. Meanwhile, non-reciprocity, whereby interactions differ in their two directions, now pervades systems from photonic and mechanical metamaterials to quantum simulators and networks. Yet, how it interplays with disorder is not understood in generality. Here we introduce the new paradigm of non-Hermitian percolation, the minimal setting in which percolation, the paradigmatic model of disorder, meets non-reciprocity --- a setting whereby each bond of a lattice is present at random and non-reciprocal in a random direction. The resulting amplification defies the archetypical tenet that connectivity alone governs the behavior of a random medium, with our results being impervious to the percolation threshold and, paradoxically, sometimes strongest in a diluted rather than an intact lattice. Percolation theory then acquires a threshold of a fundamentally different kind. A qualitatively new question arises, namely not whether a random medium connects but whether it amplifies, with an answer sometimes decided by the rarest structures of a system rather than its typical ones. Our results open a new field of disorder physics that bridges parity-time symmetry breaking, stochastic amplification and the stability of directed networks, and offer platform-agnostic design rules for amplifiers and sensors that must withstand fabrication defects.
\end{abstract}
	
\date{\today}

\maketitle

\begin{figure*}
    \includegraphics[width=\linewidth]{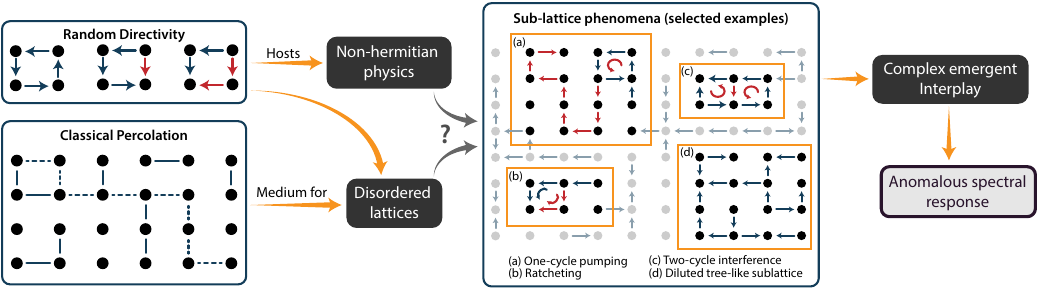}
    \caption{\textbf{Overview of Non-Hermitian percolation --- the combination of both random connectivity and randomly directed amplification.} Left: the two ingredients. Under random directivity, a particle hops with amplitude $r\geq1$ along the arrow of a bond and $1/r$ against it. The growth rate $\max\Im E$ is the largest imaginary part among the eigenvalues $E$; a plaquette whose four arrows circulate grows at the rate $\Delta=r-1/r$, which one reversed arrow (red) halves and two reversed arrows cancel. Under classical percolation, each bond is present with probability $p$ (dashed: a spanning cluster). Right: motifs that their combination produces, highlighted on one realization. (a)~One-cycle pumping, in which a circulating loop feeds an attached chain (red) that in return lowers or switches off its growth. (b)~Ratcheting, in which a loop whose arms oppose each other has no net circulation and does not amplify. (c)~Two-cycle interference, in which loops sharing a bond grow at a rate that neither attains alone. (d)~A diluted tree-like cluster, whose spectrum is real however large it is, such that it cannot amplify. The interplay of these effects, rather than the connectivity, sets the growth rate of a lattice, through the principle that amplification requires degeneracy.}
    \label{fig:overview}
\end{figure*}

\section{Introduction}
No real material or fabricated device is free of disorder, and much of condensed matter physics has been shaped by the effort to understand its effects~\cite{lee1985,evers2008,vojta2019}. Far from being a mere imperfection, disorder localizes eigenstates that would otherwise extend across the sample~\cite{anderson1958,abrahams1979}, allows rare regions to dominate the response~\cite{griffiths1969,bray1987,vojta2006} and can even induce topological phases that are absent from the defect-free limit~\cite{li2009,meier2018,stutzer2018}. Its most elementary form is structural, with bonds that are simply missing, as described by percolation, the paradigmatic model of random connectivity~\cite{broadbent1957,stauffer1994}. With each bond of a lattice present with probability $p$, a spanning cluster emerges at the percolation threshold $p_c$ ($1/2$ on the square lattice~\cite{sykes1964,kesten1980}), which governs conduction in disordered composites as much as the resilience of networks~\cite{kirkpatrick1973,saberi2015}. The spectrum of such a diluted lattice, studied as quantum percolation, moreover harbors localized eigenstates~\cite{kirkpatrick1972,shapir1982,soukoulis1991,schubert2008,dillon2014,oliveira2025,oliveira2026bkt} and extensively degenerate zero modes~\cite{sutherland1986,sanyal2016,bhola2022}. Common to these percolation problems is that every bond is reciprocal, such that it is taken for granted that the geometry of the clusters alone dictates the physics.

Non-reciprocal bonds, whose hopping amplitudes differ in the two directions, are by contrast the defining ingredient of asymmetric non-Hermitian lattices~\cite{ashida2020,bergholtz2021,okuma2023,lin2023,sone2026}. When aligned, they pump all eigenstates towards a boundary in the celebrated non-Hermitian skin effect (NHSE)~\cite{hatano1996,yao2018,kunst2018,lee2019anatomy,yokomizo2019,okuma2020} and its higher-dimensional variants~\cite{lee2019hybrid,zhang2022universal,jiang2023,wang2024amoeba,zhang2025algebraic,wu2025hybrid,zhang2026harmonic,wang2026gap}. Such non-reciprocal pumping is by now routinely demonstrated in photonic~\cite{weidemann2020,xiao2020,liu2024chiral,sun2024floquet,wang2025nonlinear}, electrical~\cite{lee2018topolectrical,helbig2020,zou2021,zhang2024nonlocal,zou2024experimental,guo2024scale,sahin2025,chen2026nonabelian,jiang2026engineering}, acoustic and mechanical~\cite{brandenbourger2019,ghatak2020,zhang2021acoustic,wang2022morphing,zhou2023,wang2023gdse,wang2026flatband} metamaterials, ultracold atoms~\cite{li2020switch,liang2022,zhao2025}, quantum Hall devices~\cite{ochkan2024,li2026discovery} and digital quantum processors~\cite{shen2025,koh2025bursts}. As none of these platforms can be built without imperfections, how disorder interplays with non-Hermiticity is a question of practical as much as of fundamental importance~\cite{kawabata2026}.

However, this interplay is not yet understood in generality. What has been established so far concerns specific forms of disorder on otherwise intact lattices. Random or quasiperiodic on-site potentials are known to compete with non-reciprocity~\cite{hatano1997,brouwer1997,goldsheid1998,feinberg1999,gong2018,jiang2019,claes2021,kawabata2021,kim2021,longhi2021solvable,sarkar2022,molignini2023,yilmaz2024,shang2025spreading,shang2025anisotropic,cai2025,fortin2025,rahul2026}, random gain and loss to reshape localization and its universality classes~\cite{longhi2019,huang2020,tzortzakakis2020,luo2021,weidemann2021,leventis2022,weidemann2022,komis2025}, and disorder to induce non-Hermitian topological phases~\cite{zhang2020tai,tang2020,lin2022anderson}. Non-reciprocity that is itself random has in turn only been studied with every bond in place~\cite{longhi2020stochastic,longhi2025,zhong2026erratic,yuan2026erratic,kokkinakis2025,cheng2025,cheng2026}, where feedback loops already amplify at a size-dependent rate~\cite{cheng2025}. A general framework is moreover lacking, since non-Bloch band theory is built on translation invariance~\cite{yokomizo2019,zhang2022universal,wang2024amoeba,zhang2025algebraic}, and non-Hermitian random-matrix theory on dense or tree-like connectivity that retains no lattice geometry~\cite{ginibre1965,girko1985,sommers1988,edelman1994,hamazaki2020,metz2019,kawabata2026,lee2016exact,lee2017generalized}. Strikingly, the most elementary disorder of all, bonds that are missing or point the wrong way, has remained unexplored for non-reciprocal lattices, even though it is a completely generic type of defect. Even the classical percolation of randomly oriented one-way bonds, studied for over four decades~\cite{redner1981,dhar1981,redner1982,grimmett2001,steinbock2025,newman2026}, has only been examined for its connectivity alone.

In this work, we lay the foundations of a new field, which we call \textit{non-Hermitian percolation}, where each bond is present with probability $p$ and non-reciprocal in a random direction [Fig.~\ref{fig:overview}]. Remarkably, this setting has not been discussed before: The few works that combine percolation with non-Hermiticity keep every bond reciprocal, while gain and losses are placed on the sites~\cite{oliveira2026} selectively, let a topological texture percolate on an intact lattice~\cite{yang2024percolation}, or add random links to an intact non-reciprocal chain~\cite{rahul2025graph}. A general theory of non-Hermitian percolation and a concrete qualitative understanding that unifies these phenomena remain elusive. Our setting lies both outside of, and above these frameworks.

We characterize each lattice by its growth rate, i.e., the largest imaginary part of its spectrum. Such a growth rate decides both the onset of amplification in non-reciprocal amplifiers and sensors~\cite{budich2020,mcdonald2020,wanjura2020,konye2024,parto2025} and the stability of sparse directed networks~\cite{may1972,sompolinsky1988,rajan2006,allesina2012,amir2016}. By combining exact diagonalization with analytic theory, we find that this growth rate is paradoxically agnostic to $p_c$. It instead sets in at an amplification threshold $p_a\propto n^{-1/2}$ of a fundamentally different kind, which is set by the first amplifying loop rather than by a spanning cluster and vanishes with the linear size $n$ of the lattice. Contrary to the expectation that missing bonds can only weaken amplification, dilution somehow enhances it. The growth rate is largest at an optimal $p$ that is unrelated to $p_c$ (Sec.~\ref{sec:dilution}). Unlike the NHSE, which hinges on a net direction of non-reciprocity and on a boundary, this amplification requires neither. Instead, it relies on an interplay of degeneracy-enabled amplification and spectral theory, since an isolated level of a real Hamiltonian cannot leave the real axis. In dilute lattices, the required degeneracy is supplied by rare loops dressed by trees, whose growth rates are quantized in a spectacular fashion. In dense lattices, it is supplied by collisions between extended levels that we describe without any fitting parameter. As the growth rate is set by the rarest loops, it moreover keeps increasing with $n$ for every $p<1$ and possesses no thermodynamic limit, in an extreme form of the rare-region effects of disordered systems~\cite{griffiths1969,vojta2006}. Our work thereby establishes non-Hermitian percolation as a field in its own right, with distinct observables, a uniquely new threshold and its own fundamental organizing principles --- an interplay between degeneracy and connectivity. It ties together thresholdless $\mathcal{PT}$ symmetry breaking~\cite{ge2014,ge2015flat}, stochastically amplified lasing~\cite{cao1999,apalkov2002,wiersma2008} and the spectra of directed networks~\cite{johnson2017}, and puts the interplay of random connectivity and non-Hermiticity on a quantitative footing, with parameter-free predictions that can be tested directly in the above platforms.

\section{Non-Hermitian percolation: Setting, Features \& Mysteries}\label{sec:phenomenology}
To give some intuition into how a randomly connected non-reciprocal lattice behaves, we first derive two exact rules on its simplest archetypal constituents, namely trees and single loops. We then show that these rules alone fail to predict the growth rate of a very slightly diluted lattice, which rises as bonds are removed.

\begin{figure*}
    \centering
    \includegraphics{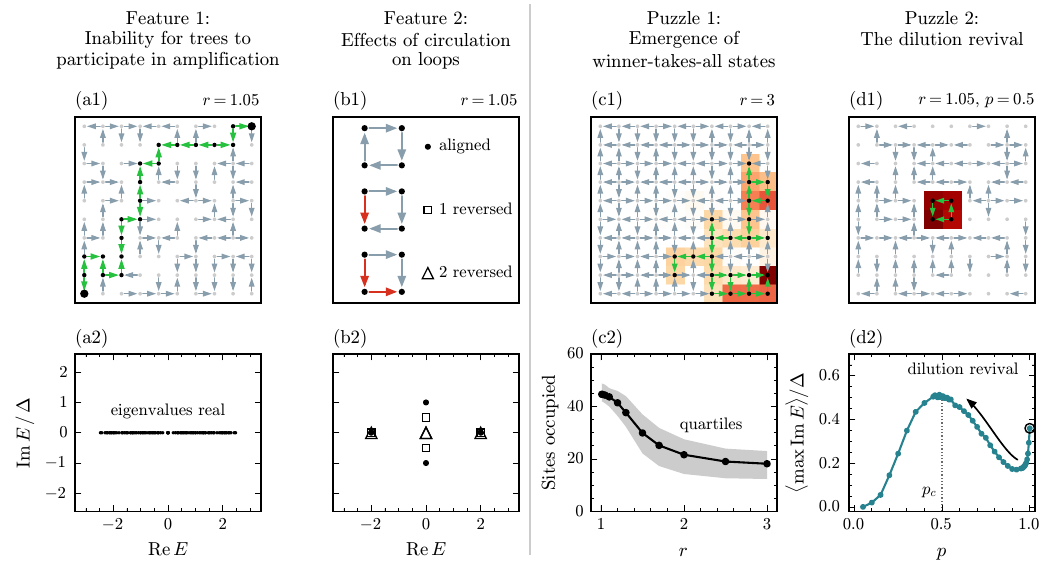}
    \caption{\textbf{Two known features of trees and loops, and two puzzles that they cannot explain: the winner-takes-all state and the dilution revival.} The top row shows example lattices, in which a particle hops with amplitude $r$ along each arrow and $1/r$ against it, and the bottom row shows their spectra or ensemble averages, with $\Delta=r-1/r$. The grey line separates the two known features on the left from the two puzzles on the right. (a1)~In a cluster without loops, here a tree that spans a $10\times10$ lattice, any two sites are connected by exactly one path, shown in green between the two large dots. (a2)~As a result, all eigenvalues $E$ of such a cluster are real. They are plotted here for $r=1.05$ and lie at the same positions for any other $r$, so that a tree never takes part in amplification. (b1)~A single plaquette can have all four arrows aligned, one arrow reversed (red) or two arrows reversed. (b2)~At $r=1.05$, these three cases grow at the rates $\Delta$, $0.50\Delta$ and $0$, respectively (circles, squares and triangles), where the growth rate $\max\Im E$ is the largest imaginary part of the spectrum. A loop therefore amplifies only if its arrows have a net circulation. (c1)~In an intact $10\times10$ lattice at $r=3$, the steady state, which is the eigenstate with the largest $\Im E$, gathers in one corner instead of spreading over the lattice. Darker red marks a larger $|\psi|^2$, sites that hold at least $1\%$ of the state are black, and the bonds between them are green. (c2)~The number of sites that the steady state occupies, $1/\sum_i|\psi_i|^4$ for a normalized $\psi$, falls from about $45$ of the $100$ sites at $r=1.01$ to about $18$ at $r=3$ (line: mean over $300$ intact lattices; band: quartiles). (d1)~In a $30\times30$ lattice at $r=1.05$ with half of its bonds removed ($p=0.5$), of which a $10\times10$ region is shown, the steady state sits on a single plaquette that is not even connected to the rest of the lattice. (d2)~At $r=1.05$ and $n=30$, the average growth rate $\langle\max\Im E\rangle$ is $0.36\Delta$ in the intact lattice (circle at $p=1$). Removing a few bonds lowers it to $0.17\Delta$ near $p=0.93$, removing about half of the bonds raises it again to its maximum of $0.51\Delta$ (arrow: the dilution revival), and removing still more lowers it to zero. Growth is already present far below the percolation threshold $p_c=1/2$ (dotted line). Every point is an average over $2000$ lattices.}
    \label{fig:rules}
\end{figure*}

Non-Hermitian percolation combines two elementary ingredients [Fig.~\ref{fig:overview}]. On an $n\times n$ square lattice under open boundary conditions (OBCs), we let every nearest-neighbour bond be present with probability $p$. For $p=1$ this is just the fully filled square lattice, and decreasing $p$ then dilutes the lattice. Every present bond is assigned an arrow that points either way with equal probability. A particle hops with amplitude $r\geq1$ along an arrow and $1/r$ against it,
\begin{equation}\label{eq:H}
    H=\sum_{i\to j}\left(r\dyad{j}{i}+r^{-1}\dyad{i}{j}\right),
\end{equation}
where the sum runs over the present bonds, with arrows from site $i$ to site $j$. As such, $r=1$ recovers Hermitian quantum percolation, $r\to\infty$ leaves a lattice of randomly oriented one-way bonds~\cite{grimmett2001}, and we define
\begin{equation}
    \Delta = r - \frac 1r
\end{equation}
which measures the non-Hermiticity in between. Since the arrows have no preferred direction, there is no net non-reciprocity and hence no NHSE to speak of.

We characterize each lattice by its growth rate $\max\Im E$, the largest imaginary part among the eigenvalues $E$ of $H$. Under the evolution $e^{-iHt}$, a generic initial state converges onto the corresponding eigenstate, which we call the steady state, while its norm grows as $e^{2\max\Im E\,t}$. As $H$ is real, its eigenvalues are either real or come in conjugate pairs, such that $\max\Im E\geq0$. We treat $p$ simply as a parameter and make no distinction between lattices that percolate and those that do not, since the growth rate will turn out to be a property of the fastest local structure rather than of the spanning cluster (Sec.~\ref{sec:dilution}). Throughout, $\langle\max\Im E\rangle$ denotes its average over lattices of the same $p$, $n$ and $r$.

\subsection{Known feature 1: Non-participation of tree-like structures}\label{sec:trees}
On a cluster without loops that has Hamiltonian $H_\text{tree}$, the non-reciprocity can be absorbed entirely into the weights of the sites. Since any two of its sites are joined by a unique path [Fig.~\ref{fig:rules}(a1)], we let $h_i$ be the number of bonds crossed along their arrows minus the number crossed against them on the path from a reference site to site $i$. Rescaling the amplitudes with $D=\mathrm{diag}(r^{h_i})$ then gives
\begin{equation}\label{eq:gauge}
    D^{-1}H_\text{tree}D=\sum_{i\to j}\left(\dyad{j}{i}+\dyad{i}{j}\right),
\end{equation}
since every hopping $r\dyad{j}{i}$ acquires the factor $r^{h_i-h_j}=1/r$ and its partner the factor $r$. As such, $H_\text{tree}$ is similar to the Hermitian adjacency matrix of the cluster, exactly as for a Hatano--Nelson chain under OBCs~\cite{hatano1996} and in line with a classical property of matrices with tree graphs~\cite{jeffries1988}. Its spectrum is hence real however large the cluster [Figs.~\ref{fig:overview}(d) and \ref{fig:rules}(a2)], with a reality that is protected by pseudo-Hermiticity~\cite{mostafazadeh2002} rather than by the $\mathcal{PT}$ symmetry with which real spectra are usually associated~\cite{bender1998,elganainy2018}. The key picture is that non-Hermiticity on a tree is invisible in the spectrum.

\begin{figure*}
    \centering
    \includegraphics{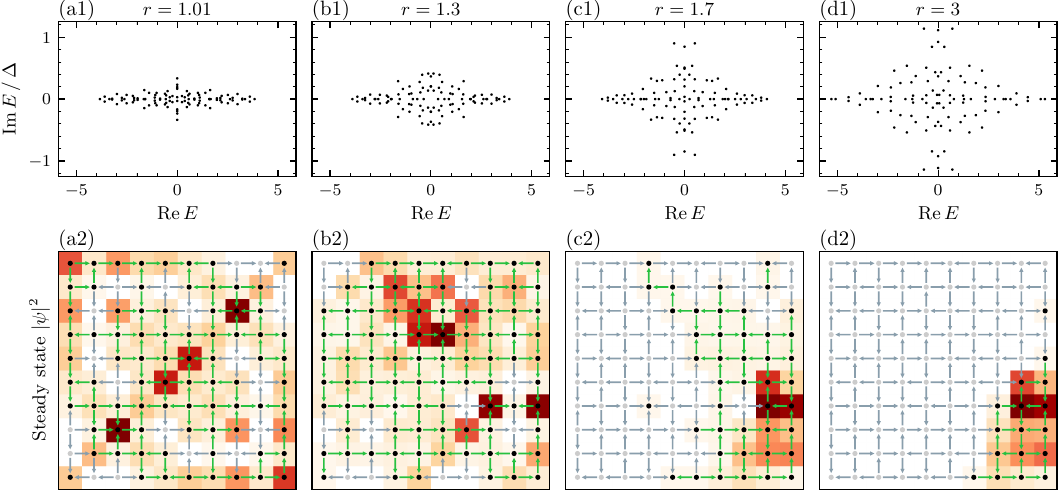}
    \caption{\textbf{Stronger non-Hermiticity condenses the steady state onto a single cluster.} One realization of the arrows on the intact lattice, where a particle hops with amplitude $r$ along each arrow and $1/r$ against it, at increasing $r$. (a1)--(d1)~Spectrum, with $\Im E$ in units of $\Delta=r-1/r$, revealing that eigenvalues leave the real axis \emph{en masse} and that the growth rate $\max\Im E$ exceeds the single-loop value $\Delta$ at $r=3$. (a2)--(d2)~Steady state $|\psi|^2$, i.e., the eigenstate with the largest $\Im E$ (darker red indicating larger weight; green arrows mark bonds between sites that carry probability density $|\psi|^2\ge 10^{-3}$), extended over the whole lattice at $r=1.01$ and $1.3$ but condensed onto one cluster of plaquettes at $r=1.7$ and $3$, opposite to the delocalization by a uniform imaginary gauge field and unrelated to any boundary. Parameters used are $n=10$, $p=1$ and $r=1.01$, $1.3$, $1.7$ and $3$ in (a)--(d).}
    \label{fig:nonherm}
\end{figure*}
\subsection{Known feature 2: Loop amplification}\label{sec:rules}
Around a loop, by contrast, the rescaling cannot close. For a loop of $L$ bonds, of which $N_\text{cw}$ point clockwise and $N_\text{ccw}$ anticlockwise, $h_i$ fails to return to its initial value by $N_\text{cw}-N_\text{ccw}$, such that the non-reciprocity can be spread evenly over the loop but not removed. The loop is then equivalent to a Hatano--Nelson ring with hoppings $\rho$ and $1/\rho$, where $\rho=r^{|N_\text{cw}-N_\text{ccw}|/L}$, whose eigenvalues are
\begin{equation}\label{eq:ring}
    E_m=\rho\,e^{-2\pi im/L}+\rho^{-1}e^{2\pi im/L},\qquad m=1,\dots,L.
\end{equation}
The single plaquette ($L=4$), which shall serve as our paradigmatic example throughout, makes this concrete [Figs.~\ref{fig:overview} and \ref{fig:rules}(b)]. Four aligned arrows give $\pm(r+1/r)$ and $\pm i\Delta$, i.e., a growth rate $\Delta$, one reversed arrow gives $\rho=\sqrt r$ and a growth rate $\sqrt r-1/\sqrt r\simeq\Delta/2$, and two reversed arrows leave the spectrum real.

One would thus expect a lattice to grow at the rate of its fastest loop, which is at most $\Delta$. On a diluted lattice, however, this expectation fails in both directions (Sec.~\ref{sec:dilution}): Branches attached to a loop lower or even switch off its growth, while loops that share bonds can outgrow $\Delta$ [Figs.~\ref{fig:overview}(a)--\ref{fig:overview}(c)], as we shall derive in Secs.~\ref{sec:dilute} and \ref{sec:ladder}. The growth rate nevertheless remains bounded, since by Bendixson's inequality~\cite{bendixson1902}, $|\Im E|$ cannot exceed the spectral norm of the anti-Hermitian part of $H$, whose entries are $\pm\Delta/2$ on every present bond. As each site has at most four bonds, this norm is at most $2\Delta$, such that
\begin{equation}\label{eq:bendixson}
    \max\Im E\leq2\Delta
\end{equation}
for any arrangement of bonds and arrows.
\begin{figure*}
	\includegraphics{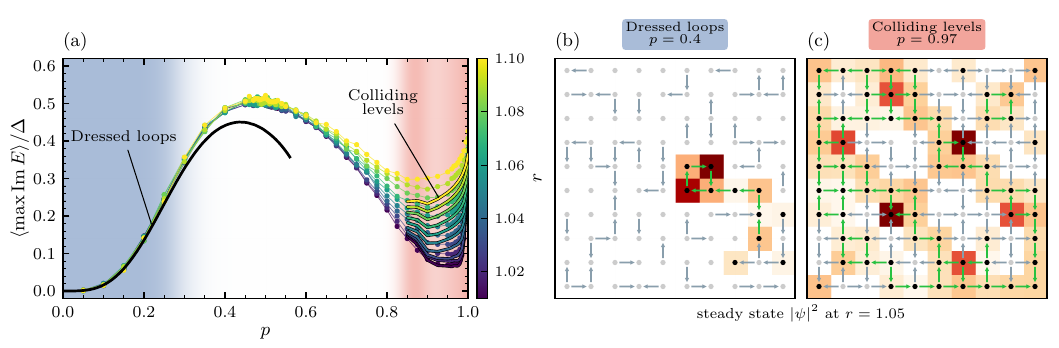}
	\caption{\textbf{Dilution enhances amplification, with a growth rate that is continuous through the percolation threshold.} (a)~Growth rate $\langle\max\Im E\rangle/\Delta$, i.e., the largest imaginary part of the spectrum averaged over lattices and divided by $\Delta=r-1/r$, versus bond probability $p$ for non-reciprocity $r=1.01$ to $1.10$ (colour), revealing an onset far below the percolation threshold $p_c=1/2$, a maximum at the optimal dilution $p^*\approx0.47$, a collapse near $p\approx0.9$ that deepens for weaker non-Hermiticity, and a revival at $p=1$. The predictions for dilute lattices, from the statistics of the fastest loop dressed by trees (black), and for dense lattices, from colliding levels (thick lines), contain no fitting parameter [Table~\ref{tab:regimes}]. Shading marks the two regimes. (b)~Steady state, i.e., the eigenstate with the largest $\Im E$, at $p=0.4$, residing on one loop dressed by trees. (c)~Steady state at $p=0.97$, extended over the lattice in the regime of colliding levels. Darker red indicates larger $|\psi|^2$, with bonds between occupied sites in green. Parameters used are $n=30$ and 2000 lattices per point in (a), and $r=1.05$ and $n=10$ in (b) and (c).}
	\label{fig:dilution}
\end{figure*}
\subsection{Puzzle 1: Emergence of winner-takes-all states}\label{sec:condense}
Before removing bonds, we isolate the role of non-Hermiticity by keeping $p=1$ and increasing $r$ on one fixed configuration of the arrows [Fig.~\ref{fig:nonherm}]. At $r=1.01$, only a few pairs of eigenvalues have left the real axis [Fig.~\ref{fig:nonherm}(a1)], and the steady state extends across the entire lattice [Fig.~\ref{fig:nonherm}(a2)]. It is assembled from the $n$-fold degenerate level at $E=0$ of the intact lattice, whose members run along the diagonals and are none other than the splash states of Ref.~\cite{tan2026splash}. As $r$ increases, eigenvalues leave the real axis \emph{en masse} [Figs.~\ref{fig:nonherm}(b1)--\ref{fig:nonherm}(d1)], the growth rate comes to exceed the single-loop value $\Delta$, and the steady state condenses onto a single cluster of a few plaquettes [Figs.~\ref{fig:nonherm}(c2) and \ref{fig:nonherm}(d2)]. Averaged over the arrows, the number of sites that it occupies, as measured by $1/\sum_i|\psi_i|^4$ for a normalized $\psi$, falls from about $45$ of the $100$ sites at $r=1.01$ to about $18$ at $r=3$ [Fig.~\ref{fig:rules}(c)]. Physically, strongly non-reciprocal bonds are effectively one-way, such that amplitude only flows downstream from the best-amplifying cluster, decaying by a factor of $r$ with every bond crossed. This winner-takes-all condensation is fundamentally distinct from the NHSE, as its location is dictated by directivity of the arrows and not by a boundary, and it is what allows the growth rate to be traced to a few loops. How one can a-priori predict such winner-takes-all states by observation of the connectivity alone is a mystery at this stage.
\subsection{Puzzle 2: The dilution revival}\label{sec:dilution}
Since removing bonds removes loops, the growth rate would naively be expected to fall with dilution. Instead, it rises until about half of the bonds are gone [Fig.~\ref{fig:rules}(d2)], as shown in Fig.~\ref{fig:dilution}(a) for ten values of $r$ between $1.01$ and $1.10$. Three anomalous features are at odds with the conventional role of connectivity. (i)~Growth sets in smoothly at small $p$, well below $p_c$, and nothing happens at $p_c$ itself. (ii)~The growth rate is maximal at an optimal dilution $p^*\approx0.47$, where it reaches about half of $\Delta$. (iii)~Adding bonds beyond $p^*$ drastically suppresses the growth, which for $r=1.01$ falls below $0.1\Delta$ near $p\approx0.9$, before the last few percent of bonds sharply revive it.

Equally telling is the dependence on $r$: Below $p\approx0.6$, the curves collapse onto each other upon dividing by $\Delta$, whereas in denser lattices they fan out, with a far more pronounced suppression for weaker non-Hermiticity. Accordingly, the steady state at $p=0.4$ resides on a single loop decorated by tree-like branches [Fig.~\ref{fig:dilution}(b)], a regime which we term dressed loops. Such a loop need not even belong to the spanning cluster, as in Fig.~\ref{fig:rules}(d1), where a plaquette that is disconnected from all other sites sets the growth rate of a $30\times30$ lattice. At $p=0.97$, it instead extends over the lattice [Fig.~\ref{fig:dilution}(c)], a regime which we term colliding levels, for reasons that Sec.~\ref{sec:dense} makes clear.

Evidently, the two rules above do not suffice, as neither the number of loops nor their circulation explains why fewer bonds amplify more, or why the two regimes respond so differently to $r$. The predictions overlaid in Fig.~\ref{fig:dilution}(a), which contain no fitting parameter, are derived in Sec.~\ref{sec:theory}. As for the leading eigenvalues of directed networks, which are governed by their cycles~\cite{johnson2017,neri2020,valigi2024}, it is not connectivity, the quantity on which percolation is built, that controls amplification.

\section{Disparate sources of amplification}\label{sec:theory}
To resolve these two puzzles, we first ask when a non-reciprocal bond can make an eigenvalue complex at all, and then trace where such situations arise in a diluted lattice. The answer to the first question is that non-reciprocal bonds amplify only where they act on degenerate, or nearly degenerate, levels (Sec.~\ref{sec:principle}). The second question thereby reduces to finding the source of this degeneracy at each $p$, for which Table~\ref{tab:regimes} serves as a map of our unified theory. In dilute lattices, degeneracy is supplied by the zero modes of rare loops, in the regime of dressed loops (Sec.~\ref{sec:dilute}). In dense lattices, it is supplied by exactly degenerate levels, by pairs of nearby levels or by the mixing of all levels, which together make up the regime of colliding levels (Sec.~\ref{sec:dense}). Each of these four mechanisms yields a prediction for $\langle\max\Im E\rangle$. They are not mutually exclusive, and each gives the largest contribution in a different part of the $(p,\Delta)$ plane.

\begin{table*}
\caption{\textbf{Disparate sources of degeneracy enabled amplification.} A map of Sec.~\ref{sec:theory}. Each mechanism supplies the degenerate or nearly degenerate levels that non-reciprocal bonds need to amplify. The four mechanisms are not mutually exclusive: Dressed loops are the special case of an exactly degenerate level that belongs to a single isolated loop, and pair collisions cross over into mean-field mixing once most levels have collided. The values stated are only where that mechanism gives the largest contribution (for the square lattice with $n=30$ [Fig.~\ref{fig:regimemap}]), and these ranges shift with the size and geometry of the lattice. For dense lattices we evaluate all three predictions for colliding levels and retain the largest [Fig.~\ref{fig:dilution}(a)], which agrees with the exact growth rate to the accuracy shown in Fig.~\ref{fig:errormaps}. Only the degenerate modes must be evaluated for each lattice, whereas the other three predictions follow from $p$, $n$ and $\Delta$ alone.}
\label{tab:regimes}
\begin{tabular*}{\linewidth}{@{\extracolsep{\fill}}llll}
\hline\hline
Mechanism (where it dominates) & Source & Inputs to theory & Growth rate\\
\hline
Dressed loops & Zero modes of an & $p$ and $n$ & Eqs.~\eqref{eq:dressed}, \eqref{eq:poisson}\\
\quad mainly $p\lesssim0.35$ & isolated loop & & \\
Colliding levels: degenerate modes & Exactly degenerate & Spectrum of $H_H$ & Eq.~\eqref{eq:degenerate}\\
\quad mainly $p\to1$, and $p\lesssim0.88$ at small $\Delta$ & level of $H_H$ & of each lattice & \\
Colliding levels: pair collisions & Two nearby levels & $\rho_H$ [Eq.~\eqref{eq:pasturmain}] & Eq.~\eqref{eq:pair} (Appendix~\ref{sec:pairs})\\
\quad mainly $0.88\lesssim p\lesssim0.99$ at small $\Delta$ & & & \\
Colliding levels: mean-field mixing & All levels collide & $\rho_H$ [Eq.~\eqref{eq:pasturmain}] & Eq.~\eqref{eq:meanfield}\\
\quad mainly $\Delta\gtrsim0.1$ & & & \\
\hline\hline
\end{tabular*}
\end{table*}

\subsection{Degeneracy-based mechanism for amplification}\label{sec:principle}
Physically, the non-Hermitian part of $H$ is antisymmetric and hence has no diagonal element in a real eigenbasis, such that it cannot shift an isolated level, i.e., an eigenvalue of the Hermitian part that no other eigenvalue shares, but can only rotate the states of a degenerate level into each other. Such a rotation, being generated by a real antisymmetric matrix, has imaginary eigenvalues, and degeneracy is thus what converts the circulation of the arrows into growth.

To make this precise, we separate Eq.~\eqref{eq:H} into its symmetric and antisymmetric parts, $(H\pm H^T)/2$, which for the real matrix $H$ are its Hermitian and anti-Hermitian parts. Every bond contributes the amplitude $(r+1/r)/2$ to the former and $\pm(r-1/r)/2$ to the latter, such that
\begin{equation}\label{eq:decomp}
    H=tH_H+\frac{\Delta}{2}H_{AH},\qquad t=\frac12\left(r+\frac1r\right),
\end{equation}
where $H_H$ is the adjacency matrix of the diluted lattice and the antisymmetric $H_{AH}$ carries $+1$ along and $-1$ against each arrow. Since $t=\sqrt{1+\Delta^2/4}$, the Hermitian part is hardly affected by weak non-Hermiticity, and we treat $\frac\Delta2H_{AH}$ as a perturbation of $tH_H$, whose eigenvectors $u_m$ can be chosen real, with eigenvalues $t\lambda_m$. The first-order shift of a level is the expectation value of the perturbation in its eigenvector, which vanishes in every real vector by the antisymmetry of $H_{AH}$,
\begin{equation}\label{eq:firstorder}
    u_m^TH_{AH}u_m=\sum_{i\to j}\left(u_{m,j}u_{m,i}-u_{m,i}u_{m,j}\right)=0,
\end{equation}
since the two terms of every bond cancel. An isolated level hence does not respond to the non-Hermiticity at first order. At second order, its couplings $b_{mm'}=u_m^TH_{AH}u_{m'}=-b_{m'm}$ to the other levels give
\begin{equation}\label{eq:secondorder}
    E_m\simeq t\lambda_m-\frac{\Delta^2}{4t}\sum_{m'\neq m}\frac{b_{mm'}^2}{\lambda_m-\lambda_{m'}},
\end{equation}
which is real and differs from the familiar repulsion between Hermitian levels by its sign, since the product $b_{mm'}b_{m'm}$ is negative. Each level is thus attracted towards its neighbours rather than repelled by them, as familiar from dissipatively coupled modes~\cite{harder2018}. Indeed, as $H$ is real, its complex eigenvalues come in conjugate pairs, such that an isolated level cannot leave the real axis at any order, and can only do so by first meeting another level.

For a degenerate level with real orthonormal eigenvectors $u_1,\dots,u_g$, first-order perturbation theory instead diagonalizes the $g\times g$ matrix with entries $b_{mm'}$, i.e., the projection of $H_{AH}$ onto the level. Being real and antisymmetric, this matrix is $i$ times a Hermitian matrix, such that its eigenvalues are imaginary and come in pairs $\pm i\mu$, giving $E=t\lambda\pm i\frac\Delta2\mu$ and hence
\begin{equation}\label{eq:degenerate}
    \boxed{\max\Im E=\frac{\Delta}{2}\,\mu_{\max}}
\end{equation}
The recurring principle in the rest of this paper is that \textbf{amplification requires degeneracy}.

The circulating plaquette of Sec.~\ref{sec:rules} is the archetypal example. With its sites numbered $1$ to $4$ along the arrows, its Hermitian part has the eigenvalues $\pm2$ and a doubly degenerate level at zero, which is spanned by the two zero modes
\begin{equation}\label{eq:zeromodes}
    \psi_\bullet=\frac{1}{\sqrt2}(1,0,-1,0)^{T},\qquad\psi_\circ=\frac{1}{\sqrt2}(0,1,0,-1)^{T},
\end{equation}
one on each sublattice of the bipartite square lattice. Each of the four bonds contributes $1/2$ to their coupling, $\psi_\circ^TH_{AH}\psi_\bullet=2$, such that the projection of $H_{AH}$ onto the level has the eigenvalues $\pm2i$. Equation~\eqref{eq:degenerate} then returns $\mu_{\max}=2$ and the growth rate $\Delta$, in agreement with the exact eigenvalues $\pm i\Delta$ of Eq.~\eqref{eq:ring}, while the two isolated levels merely move from $\pm2$ to $\pm2t$.

\begin{figure}
    \includegraphics{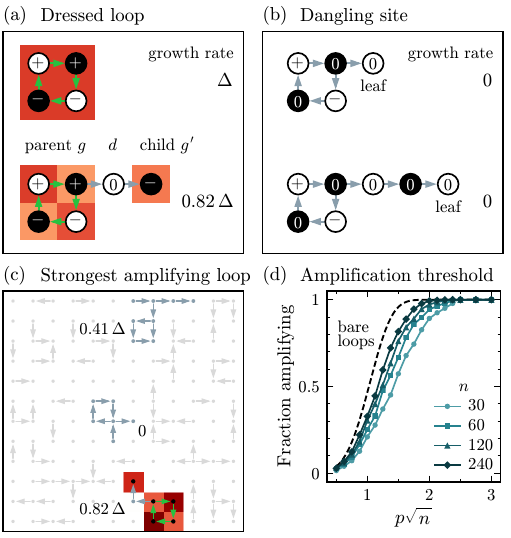}
    \caption{\textbf{A dilute lattice amplifies at the rate of its strongest loop, which attached trees can weaken or switch off.} Filled and open circles mark the two sublattices, with the signs of their zero modes. (a)~Dressed loop: A circulating loop grows at the rate $\Delta=r-1/r$. On a tree, the neighbour of a site $d$ nearer the loop is its parent $g$, and those further out are its children $g'$. A two-site chain forces one mode onto the child, which draws weight (red, $|\psi|^2$) off the loop and lowers the rate to $0.82\Delta$ at $r=1.05$. (b)~Dangling site: A leaf, i.e., a tree site without children, forces the mode of the other sublattice to vanish (zeros), which stops the growth. (c)~Strongest amplifying loop: Every loop grows at its own rate (labels), and the steady state (red) resides on the strongest one. (d)~Amplification threshold: The fraction of lattices that amplify approaches the count of bare loops (dashed) as $n$ grows, such that the threshold falls as $n^{-1/2}$. Parameters used are $r=1.05$ throughout, $n=12$ and $p=0.3$ in (c), and $2000$ lattices per point in (d).}
    \label{fig:loops}
\end{figure}
Degeneracy alone is not sufficient, however. The trees of a dilute lattice host many degenerate zero modes~\cite{sutherland1986} and yet do not amplify, because the projection of $H_{AH}$ onto them vanishes [Eq.~\eqref{eq:gauge}], and a plaquette with two reversed arrows likewise keeps its degenerate level but has no net circulation. Amplification thus requires both a degenerate level and a circulation of the arrows that couples its states. In a dilute lattice, the two are supplied together by a single loop (Sec.~\ref{sec:dilute}), whereas in a dense lattice they are supplied by the extended levels of $H_H$, which either coincide exactly or lie close enough for the non-reciprocal bonds to make them collide (Sec.~\ref{sec:dense}).

\subsection{Regime 1: Dilute lattices}\label{sec:dilute}
Having established the principle behind amplification, we first apply it to dilute lattices ($p\lesssim p_c$), where loops are rare and far apart, and where a loop typically carries tree-like branches [Fig.~\ref{fig:dilution}(b)]. Figure~\ref{fig:loops} summarizes the four steps that follow, from a single loop to an ensemble of lattices. Throughout, we gauge all trees to be Hermitian through Eq.~\eqref{eq:gauge}, which leaves the non-reciprocity on the loop alone, and work to first order in $\Delta$, where $t\simeq1$.

\subsubsection{Growth rate of a dressed loop}
For a bare circulating plaquette, the two zero modes of Eq.~\eqref{eq:zeromodes} give the growth rate $\Delta$ [Fig.~\ref{fig:loops}(a), top]. When trees are attached, each zero mode persists only if it can be continued onto them. A zero mode on the black sublattice must satisfy, at every white site, the condition that its amplitudes on the neighbouring black sites sum to zero, which is what $H_H\psi=0$ demands. For a white tree site $d$, we call its neighbour on the side of the loop its parent $g$ and its neighbours on the far side its children $g'$ [Fig.~\ref{fig:loops}(a), bottom], such that the condition reads
\begin{equation}\label{eq:constraint}
    \psi_g+\sum_{g'\in\text{child}(d)}\psi_{g'}=0.
\end{equation}
A nonzero amplitude on a loop site hence forces nonzero amplitudes further out on every tree that hangs from it. Before normalization, $\psi_\bullet$ keeps its amplitudes $\pm1$ on the two black sites of the loop, while a weight $a_\bullet$ is forced onto the trees, and likewise $a_\circ$ for $\psi_\circ$, such that the two modes acquire the squared norms $2+a_\bullet$ and $2+a_\circ$. As $H_{AH}$ acts only on the loop, where the amplitudes are unchanged, its coupling between the two normalized modes is reduced from $2$ to $4/\sqrt{(2+a_\bullet)(2+a_\circ)}$, and Eq.~\eqref{eq:degenerate} yields the growth rate of what we term a dressed loop,
\begin{equation}\label{eq:dressed}
    \max\Im E=\frac{2\Delta}{\sqrt{(2+a_\bullet)(2+a_\circ)}},
\end{equation}
with $\Delta$ halved for a loop with one reversed arrow (Appendix~\ref{sec:appdressed}). The trees thus enter solely through the normalization of the two zero modes.

The leaked weights $a_\bullet$ and $a_\circ$ follow from Eq.~\eqref{eq:constraint} by a recursion that starts at the leaves, i.e., the tree sites without children, and proceeds towards the loop. Where a white site $d$ has several children, Eq.~\eqref{eq:constraint} fixes only the sum of their amplitudes, and the relevant mode is the one of smallest norm, as it retains the largest share of its weight on the loop. Writing the weight of the subtree rooted at a black site $g$ as $W_g\psi_g^2$ and that of the subtree hanging from $d$ as $C_d\psi_g^2$, with $g$ the parent of $d$, this minimization distributes the amplitudes as $\psi_{g'}\propto1/W_{g'}$ and gives
\begin{equation}\label{eq:mainrecursion}
    W_g=1+\sum_{d\in\text{child}(g)}C_d,\qquad \frac1{C_d}=\sum_{g'\in\text{child}(d)}\frac1{W_{g'}},
\end{equation}
with $W_g=1$ on a leaf (Appendix~\ref{sec:appweights}). The weight $a_\bullet$ is the sum of $C_d$ over the white tree sites attached to the two black sites of the loop, and $a_\circ$ follows by exchanging the two colours. A two-site chain, for instance, has a single child that is a leaf, such that $C_d=1$, $a_\bullet=1$ and the loop grows at $2\Delta/\sqrt6\approx0.82\Delta$ [Fig.~\ref{fig:loops}(a), bottom]. A forked branch, in which $d$ has two leaves as children, has $C_d=1/2$ and grows at $2\Delta/\sqrt5$, and a chain of even length $2m$ has $C_d=m$ and grows at $2\Delta/\sqrt{4+2m}$. The key picture is that a loop amplifies only to the extent that its trees leave its two zero modes intact, and that its growth rate is quantized, since the leaked weights take discrete values.

\subsubsection{Single-site dangling suppression}
A branch can also remove a zero mode altogether. A single dangling site is a white leaf, for which Eq.~\eqref{eq:constraint} contains no children and forces $\psi_g=0$ on the loop site that it is attached to, i.e., $C_d\to\infty$ in Eq.~\eqref{eq:mainrecursion} [Fig.~\ref{fig:loops}(b), top]. The zero mode on that sublattice is thereby lost, and with it the degeneracy, such that one added site switches off a perfectly circulating loop, opposite to what a count of loops would predict. Chains of odd length end on such a leaf and do the same [Fig.~\ref{fig:loops}(b), bottom], in a parity effect reminiscent of the switching by tails in coupled Hatano--Nelson chains~\cite{sahin2026switching}.

This switching is no artefact of perturbation theory, as the five-site cluster can be solved exactly. Eliminating the dangling site leaves the condition $E=G(E)$, where $G(E)$ is the Green's function of the circulating plaquette at the site of attachment. With the four eigenvalues $\pm(r+1/r)$ and $\pm i\Delta$ of the plaquette, each of which has the weight $1/4$ on every site, this condition reduces, apart from the root $E=0$, to $E^4-5E^2+2-(r^2-r^{-2})^2=0$ (Appendix~\ref{sec:appdangling}). Its two roots $E^2$ are both positive, and the spectrum hence entirely real, as long as $(r^2-r^{-2})^2<2$, i.e., for
\begin{equation}\label{eq:rcrit}
    r<(2+\sqrt3)^{1/4}\approx1.39,
\end{equation}
far beyond the perturbative regime. Only above this value does the loop grow again, at a rate that recovers towards $\Delta$ and reaches $2.57$ at $r=3$, where $\Delta=2.67$. This suppression is not specific to the square lattice: One dangling site likewise keeps the spectrum of a circulating loop of six bonds, the shortest loop of the honeycomb lattice, entirely real up to $r\approx1.09$, and that of a loop of three bonds, the shortest loop of the kagome lattice, up to $r\approx1.18$.

\subsubsection{Zooming out: strongest-loop statistics}
A dilute lattice grows at the rate of its strongest amplifying loop, on which its steady state resides [Fig.~\ref{fig:loops}(c)], such that its average growth rate is a matter of extreme-value statistics~\cite{majumdar2020}. Each of the $(n-1)^2$ plaquettes hosts a loop that grows faster than $x\Delta$ only with a small probability, and distant plaquettes do so independently of each other. The number $k$ of such loops in a lattice is hence Poisson distributed, $P(k)=\Lambda^ke^{-\Lambda}/k!$, with a mean $\Lambda(x)$, as for the counts of small subgraphs in random graphs~\cite{bollobas2001}. The probability that no loop grows faster than $x\Delta$ is then $P(0)=e^{-\Lambda(x)}$, which we identify as the cumulative distribution function of $\max\Im E$. Since the mean of a quantity that lies between $0$ and $\Delta$ is the integral of one minus this function, we obtain
\begin{equation}\label{eq:poisson}
    \boxed{\frac{\langle\max\Im E\rangle}{\Delta}=\int_0^1\left[1-e^{-\Lambda(x)}\right]\dd{x}}
\end{equation}
We can compute the mean $\Lambda(x)$ by counting. A plaquette is present with probability $p^4$, and of its $16$ arrow configurations $2$ circulate fully and $8$ have one reversed arrow, which halves the growth rate. Denoting by $F(x)$ the probability that a circulating plaquette still grows faster than $x\Delta$ once it is dressed, i.e., that $2/\sqrt{(2+a_\bullet)(2+a_\circ)}>x$ in Eq.~\eqref{eq:dressed}, we have
\begin{equation}\label{eq:lambda}
    \Lambda(x)=(n-1)^2p^4\left[\frac18F(x)+\frac12F(2x)\right].
\end{equation}
In the limit $p\to0$, almost all loops are bare, such that $F(x)=1$ for $x<1$. Then $\Lambda(x)=\frac58(n-1)^2p^4$ for $x<1/2$ and $\frac18(n-1)^2p^4$ for $1/2\leq x<1$, and Eq.~\eqref{eq:poisson} reduces to $\langle\max\Im E\rangle/\Delta\simeq1-\frac12[e^{-5(n-1)^2p^4/8}+e^{-(n-1)^2p^4/8}]$.

At finite $p$, however, an interior plaquette remains bare only if its eight outward bonds are all absent, i.e., with a probability $(1-p)^8$ that is already as small as $0.17$ at $p=0.2$. Dressing is hence ubiquitous, and $F(x)$ must account for the distribution of the leaked weights. This distribution is endogenous, i.e., generated by the lattice itself rather than imposed from outside, since the dilution that creates a loop also grows the trees that dress it. We therefore let each of the two outward bonds of every loop site, and each of the three further bonds of every tree site, be present with the same probability $p$ [Fig.~\ref{fig:regime1}(a)], and neglect that distant branches may reconnect. The leaked weights are then sampled by iterating Eq.~\eqref{eq:mainrecursion} over a population of such random trees, in the manner of the cavity method~\cite{abouchacra1973,rogers2008,metz2019} (Appendix~\ref{sec:appsampling}). Without any fitting parameter, the resulting distribution $e^{-\Lambda(x)}$ of the growth rate [Fig.~\ref{fig:regime1}(b)] and its mean [black curve in Fig.~\ref{fig:dilution}(a)] agree with exact diagonalization up to $p\approx0.35$, beyond which loops begin to share bonds. The same construction applies to the kagome and honeycomb lattices, whose shortest loops have three and six bonds [Eq.~\eqref{eq:appendixloops}], with an accuracy that is highest on the kagome lattice and lowest on the honeycomb lattice, where loops are rarest [Fig.~\ref{fig:lowpdelta}].

Equation~\eqref{eq:poisson} also identifies where amplification begins, since a lattice amplifies at all with probability $1-e^{-\Lambda(0)}$. In the bare limit, $\Lambda(0)=\frac58(n-1)^2p^4$ is the mean number of amplifying loops, and setting it to unity gives what we term the amplification threshold,
\begin{equation}\label{eq:pa}
    p_a\simeq\left(\frac85\right)^{1/4}n^{-1/2},
\end{equation}
which marks the first appearance of an amplifying loop rather than of a spanning cluster, akin to the thresholds for small subgraphs in random graphs~\cite{bollobas2001} (Appendix~\ref{sec:appthreshold}). Unlike the percolation threshold, at which a spanning cluster appears ever more abruptly as the lattice grows, the amplification threshold is a smooth crossover: The probability that a lattice amplifies, $1-e^{-(p/p_a)^4}$ in the bare limit, is a function of $p/p_a$ alone and does not sharpen with $n$ [Fig.~\ref{fig:loops}(d)]. As dressing becomes negligible for $p\to0$, the scaling $p_a\propto n^{-1/2}$ is exact for large lattices, where a lattice amplifies at any $p>0$, long before it percolates, while at accessible sizes dressing merely raises the prefactor. For $r=1.05$, half of the lattices amplify at $p\sqrt n\approx1.43$, $1.28$, $1.24$ and $1.17$ for $n=30$, $60$, $120$ and $240$, which approaches the bare value $(\frac85\ln2)^{1/4}\approx1.03$ only slowly. That $p_a$ depends on $n$ at all anticipates the absence of a thermodynamic limit, to which we return in Sec.~\ref{sec:size}.

\subsection{Regime 2: Dense lattices}\label{sec:dense}
\begin{figure}
    \centering
    \includegraphics{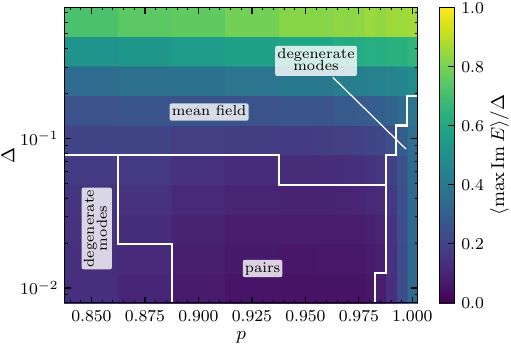}
    \caption{\textbf{Regimes of amplification on the square lattice.} Growth rate $\langle\max\Im E\rangle$ of the lattice obtained by exact diagonalisation, normalised to the single loop amplification $\Delta$, shown as a function of $\Delta$ and $p$. For high $\Delta$, the ubiquitous collisions of the eigenmodes lends itself to a description by mean field theory. For lower $\Delta$, the highest amplification modes are generated either by degenerate modes or by collisions of eigenvalue pairs.}
    \label{fig:regimemap}
\end{figure}
In dense lattices the steady state no longer resides on a loop but extends over the lattice [Fig.~\ref{fig:dilution}(c)], yet the same principle applies, now to the extended levels of $H_H$. Degeneracy then arises in the three ways listed in Table~\ref{tab:regimes}, each of which we turn into a prediction for $\langle\max\Im E\rangle$, retaining the largest of the three [thick lines in Fig.~\ref{fig:dilution}(a)]. Which of the three is the largest depends on both $p$ and $\Delta$, as mapped out in Fig.~\ref{fig:regimemap}.

Their common input is the density of states $\rho_H(\lambda)$ of the Hermitian part, which we obtain by treating the missing bonds as a random perturbation of the intact lattice. To this end, we write $H_H=pA_0+\delta A$, where $A_0$ is the adjacency matrix of the intact lattice and $\delta A$ takes the value $1-p$ on every present and $-p$ on every absent bond, such that its elements have zero mean and the variance $p(1-p)$. Between two Bloch states of $A_0$, which have the weight $1/n^2$ on every site, each of the $2n^2$ bonds contributes about $2p(1-p)/n^4$ to the variance of the elements of $\delta A$, which is hence close to $4p(1-p)/n^2$ [Eq.~\eqref{eq:dAvar}]. Replacing $\delta A$ by a random matrix of this variance yields a self-consistent equation of Pastur type~\cite{pastur1972} for the Green's function $G(z)=n^{-2}\Tr(z-H_H)^{-1}$,
\begin{equation}\label{eq:pasturmain}
    G(z)=G_0\big(z-4p(1-p)\,G(z)\big),
\end{equation}
where $G_0(z)$ is the corresponding Green's function of $pA_0$, and from which $\rho_H(\lambda)=-\Im G(\lambda+i0^+)/\pi$ follows. Dilution thereby narrows the band to about $|\lambda|\leq4p$ and broadens its van Hove singularity at $\lambda=0$ [Appendix~\ref{subsec:hermpercolation} and Fig.~\ref{fig:hermitianpercolation}].

\subsubsection{Exactly degenerate levels}
First, $H_H$ can possess exactly degenerate levels, to which Eq.~\eqref{eq:degenerate} applies directly. On the intact lattice, its eigenvalues are $2\cos[\pi a/(n+1)]+2\cos[\pi b/(n+1)]$ with $a,b=1,\dots,n$, which vanish for the $n$ combinations with $a+b=n+1$. This $n$-fold level at $E=0$ (Sec.~\ref{sec:condense}) accounts for the resurgence in amplification as $p\to1$, and is destroyed by the first few missing bonds, which confines this mechanism to a narrow strip next to $p=1$ [right edge of Fig.~\ref{fig:regimemap}].. For $p\lesssim0.88$, zero modes instead reappear around the corners carved out by missing bonds, where amplitudes of alternating sign on one sublattice cancel on every neighbouring site, as protected by the sublattice symmetry~\cite{sutherland1986,bhola2022}. One $10\times10$ lattice at $p=0.875$ already hosts eight of them [Fig.~\ref{fig:degenerate}]. As these degenerate modes hinge on the detailed structure of each lattice, we obtain each degenerate level by exact diagonalization of $H_H$ and evaluate Eq.~\eqref{eq:degenerate} case by case, with $\mu_{\max}$ the largest eigenvalue, in magnitude, of $H_{AH}$ projected onto that level (Appendix~\ref{sec:degenerate}).

\subsubsection{Pair collisions}
Two levels $t\lambda_1$ and $t\lambda_2$ that are merely close collide once their coupling $b=u_1^TH_{AH}u_2$ is strong enough. Restricting Eq.~\eqref{eq:decomp} to the two levels gives
\begin{equation}\label{eq:twolevel}
    t\begin{pmatrix}\lambda_1&0\\0&\lambda_2\end{pmatrix}+\frac\Delta2\begin{pmatrix}0&b\\-b&0\end{pmatrix},
\end{equation}
with the eigenvalues $E=\frac t2(\lambda_1+\lambda_2)\pm\frac12[t^2(\lambda_1-\lambda_2)^2-\Delta^2b^2]^{1/2}$. The antisymmetric coupling thus pulls the two levels together, in line with Eq.~\eqref{eq:secondorder}, until they coalesce at an exceptional point at $\Delta|b|=t|\lambda_1-\lambda_2|$, beyond which they form a conjugate pair with
\begin{equation}\label{eq:pair}
    \Im E=\frac12\sqrt{\Delta^2b^2-t^2(\lambda_1-\lambda_2)^2}.
\end{equation}
Unlike Eq.~\eqref{eq:degenerate}, such pair collisions possess a threshold.

Their statistics follows from that of the spacing and of the coupling, in the spirit of weakly non-Hermitian random matrices~\cite{efetov1997,fyodorov1997}. We write the spacing of two neighbouring levels at the energy $\lambda$ as $\xi/[n^2\rho_H(\lambda)]$, where $\xi$ has unit mean and follows the Wigner surmise~\cite{wigner1951,landon2017,livan2018}, i.e., the probability density $\frac{\pi\xi}2e^{-\pi\xi^2/4}$, which vanishes for $\xi\to0$ since the levels of the Hermitian part repel. The coupling $b$ is a sum over all present bonds of terms whose signs are set by the random arrows, and is hence Gaussian with zero mean and the variance $\sigma_b^2=(4p/n^2)[1-\lambda^2/(4p)^2]$. Its leading term is the number of present bonds, $2pn^2$, times the typical squared contribution $2/n^4$ of one bond between two extended states. Averaging Eq.~\eqref{eq:pair} over $\xi$ and $b$ gives the mean number of pairs that grow faster than a given rate [Eq.~\eqref{eq:paircount}], from which $\langle\max\Im E\rangle$ follows by the same extreme-value argument that led to Eq.~\eqref{eq:poisson} (Appendix~\ref{sec:pairs}).

Two estimates explain the collapse of the growth rate in Fig.~\ref{fig:dilution}(a). A colliding pair cannot grow faster than $\Delta|b|/2$, which is of order $\Delta\sigma_b/2\approx\Delta\sqrt p/n$, and level repulsion makes close pairs scarce. Weakly non-Hermitian lattices are therefore almost inert near $p\approx0.9$, where exact degeneracies are scarce as well [``pairs'' in Fig.~\ref{fig:regimemap}].. Collisions proliferate only once the typical coupling $\Delta\sigma_b\approx2\Delta\sqrt p/n$ exceeds the mean level spacing $t/(n^2\rho_H)\approx8p/n^2$, for which we take the mean density of states $1/(8p)$ of a band of width $8p$. This is the case for $\Delta\gtrsim4\sqrt p/n$, which lies near $\Delta\approx0.1$ for $n=30$, comparable to the boundary in Fig.~\ref{fig:regimemap} above which mean-field mixing dominates..

\subsubsection{Mean-field mixing}
Beyond this crossover essentially all levels have collided, and a description in terms of pairs no longer applies. In the eigenbasis of $H_H$, the elements of $H_{AH}$ between two levels $\lambda$ and $\lambda'$ then act as independent Gaussian variables of zero mean and variance $(4p/n^2)[1-\lambda\lambda'/(4p)^2]$, by the same counting as for $\sigma_b^2$. As such, $H$ becomes the sum of a Hermitian matrix with the known density of states $\rho_H$ and an anti-Hermitian Gaussian random matrix. The eigenvalues of such a sum fill a region of the complex plane whose boundary is known~\cite{hall2022}, and which we adapt to the energy-dependent variance above: It is $|\Im E|\leq2v(x)$, where $x$ parametrizes $\Re E$ and $v(x)$ solves
\begin{equation}\label{eq:meanfield}
    p\Delta^2\int\frac{\rho_H(\lambda)\,w(x,\lambda)\dd{\lambda}}{(x-t\lambda)^2+v^2}=1,
\end{equation}
with $w(x,\lambda)=1-x\lambda/[t(4p)^2]$ (Appendix~\ref{sec:meanfield}). Physically, Eq.~\eqref{eq:meanfield} balances the strength $p\Delta^2$ of the random coupling against the distance of the point $x+iv$ from the unperturbed levels $t\lambda$. For weak non-Hermiticity, $v$ is small compared with the width of the band, such that the Lorentzian in Eq.~\eqref{eq:meanfield} acts as a delta function of weight $\pi/v$ and $v(x)\simeq(\pi p\Delta^2/t)\,\rho_H(x/t)\,w(x,x/t)$. The boundary hence scales as $\Delta^2$ and is highest at the centre of the band, where the density of states peaks, which is why the curves in Fig.~\ref{fig:dilution}(a) fan out in dense lattices once divided by $\Delta$, and why the normalized growth rate in Fig.~\ref{fig:regimemap} rises with $\Delta$ throughout the region of mean-field mixing. This mean-field mixing bounds the cloud of eigenvalues well [Fig.~\ref{fig:meanfield}], but underestimates the growth rate, which is set by rare localized modes beyond the boundary.

These three mechanisms carry over to the honeycomb and kagome lattices, where a van Hove level and an extensively degenerate flat band~\cite{bergman2008,banerjee2024flatbands} take over the role of the zero modes, although pair collisions overestimate the growth on the honeycomb lattice (Appendix~\ref{sec:pairs}).

\section{Further Insights}\label{sec:insights}
\begin{figure*}
    \centering
    \input{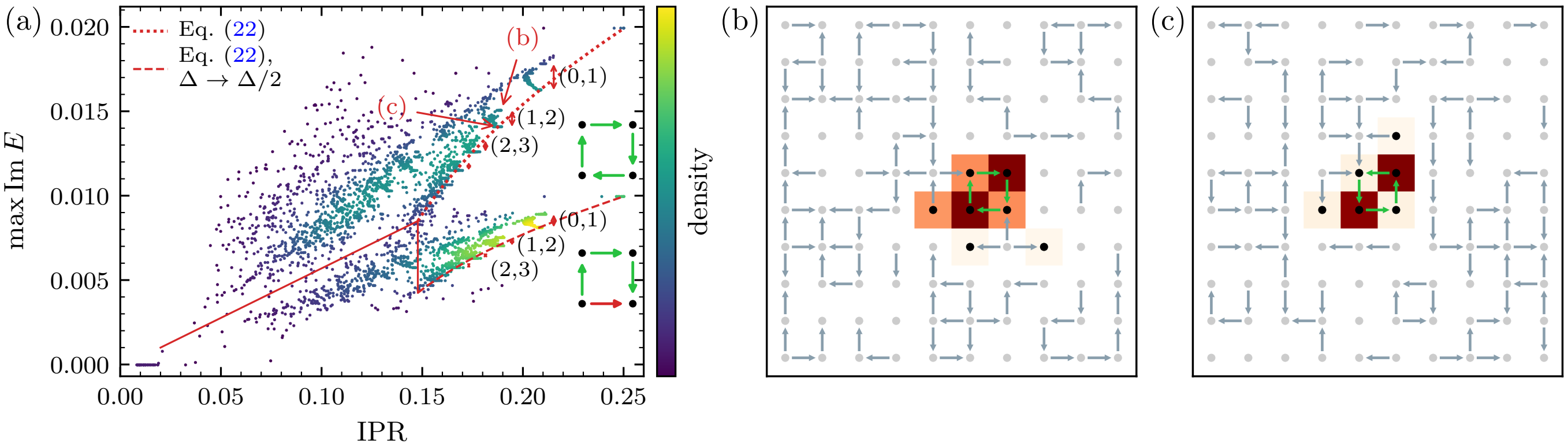}
    \caption{\textbf{Dressed loops quantize the growth rate into a hierarchically sorted ladder.} (a)~Growth rate $\max\Im E$, i.e., the largest imaginary part of the spectrum, versus inverse participation ratio $\mathrm{IPR}=\sum_i|\psi_i|^4/\sum_i|\psi_i|^2$ of the steady state $\psi$, with one point per lattice (colour: local density of points), revealing that the lattices sort into two branches, from loops whose four arrows circulate (upper inset) and loops with one reversed arrow (lower inset, red). Each branch consists of discrete clusters, at the quantized growth rates $2\Delta/\sqrt k$ with integer $k\geq4$ on the upper branch and at half these values on the lower one, where $\Delta=r-1/r$ (red lines: guides along each branch), and every cluster splits into two fingers, labelled $(i,j)$ by the number of sites outside the loop that carry appreciable weight in the upper and lower finger. (b),(c)~Steady states from the upper and lower finger of cluster $(1,2)$ on the upper branch, supported on one and two sites outside the loop, respectively. Parameters used are $p=0.5$, $r=1.01$ ($\Delta\approx0.0199$), $n=30$ and 5000 lattices.}
    \label{fig:ladder}
\end{figure*}
\begin{figure*}
    \centering
    \includegraphics{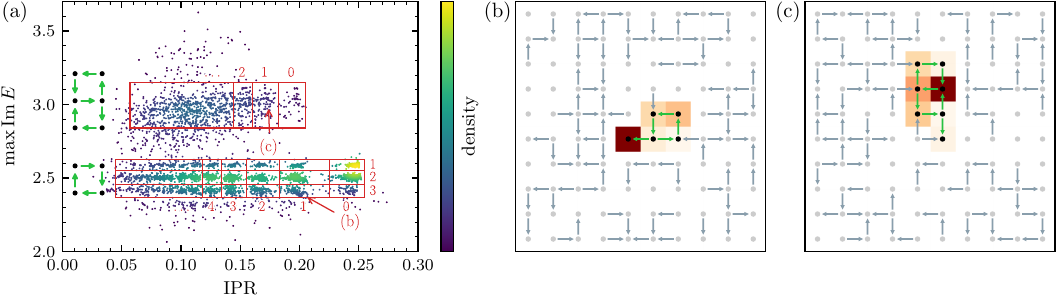}
    \caption{\textbf{Strong non-Hermiticity re-sorts the ladder into a grid and lets loop pairs outgrow single loops.} (a)~Growth rate $\max\Im E$ versus inverse participation ratio of the steady state, with one point per lattice as in Fig.~\ref{fig:ladder}(a), but for strong non-reciprocity $r=3$ ($\Delta=r-1/r\approx2.67$), revealing that loops with a reversed arrow no longer appear and that single circulating loops (lower inset) form a grid. Its rows are labelled by the number of bonds linking the loop to the rest of the lattice ($1$--$3$) and its columns by the number of outside sites carrying the steady state ($0$--$4$). Two loops sharing a bond (upper inset) form a separate branch above $\Delta$, labelled by the number of outside sites ($0$--$2$), indicating that composites outgrow single loops. (b)~Steady state from the $(1,3)$ box of the lower branch. (c)~Steady state from the upper branch, with one outside site. Parameters used are $p=0.5$, $r=3$, $n=30$ and 5000 lattices.}
    \label{fig:grid}
\end{figure*}

\subsection{The quantized growth rate ladder}\label{sec:ladder}
The quantization predicted by Eq.~\eqref{eq:dressed} becomes directly visible once every lattice is resolved by the spatial extent of its steady state $\psi$, which we measure through the inverse participation ratio (IPR), $\mathrm{IPR}=\sum_i|\psi_i|^4/\sum_i|\psi_i|^2$, such that a normalized state spread evenly over $m$ sites has $\mathrm{IPR}=1/m$.

\subsubsection{Weak non-Hermiticity}
In Fig.~\ref{fig:ladder}(a), each lattice at $p=0.5$ and $r=1.01$ is a point whose colour gives the local density of points, i.e., how often that outcome occurs. The fractal-like formation points to an immensely rich structure. The points sort themselves into the dressed loops of Table~\ref{tab:regimes}. They first split into two branches, the upper from loops whose four arrows circulate and the lower from loops with one reversed arrow. The lower branch lies at half the growth rate and is more densely populated, there being four times as many such configurations. Each branch consists of discrete clusters lined up along a diagonal, and each cluster in turn splits into two fingers [Figs.~\ref{fig:ladder}(b) and \ref{fig:ladder}(c)].

Equation~\eqref{eq:dressed} accounts for this intricate structure quantitatively, since to first order the steady state is the combination $(\psi_\bullet+i\psi_\circ)/\sqrt2$ of the two normalized zero modes, which share its weight equally. For loops dressed by chains on a single sublattice, on which all nonzero amplitudes of a zero mode are equal in magnitude, eliminating the leaked weight through Eq.~\eqref{eq:dressed} yields
\begin{equation}\label{eq:iprline}
    \mathrm{IPR}=\frac18\left[1+\left(\frac{\max\Im E}{\Delta}\right)^2\right],
\end{equation}
which is the diagonal along which the clusters of the upper branch line up, since every dressing lowers the growth rate and the IPR together. The bare loop sits at its upper end, $(\mathrm{IPR},\max\Im E)=(1/4,\Delta)$, and the lower branch obeys the same relation with $\Delta\to\Delta/2$. The first cluster below the bare loop comprises the two simplest dressings, a forked branch and a two-site chain, at $2\Delta/\sqrt5$ and $2\Delta/\sqrt6$ and nearly the same IPR, which are precisely its two fingers. Indeed, exact diagonalization of these clusters at $r=1.01$ gives $(\mathrm{IPR},\max\Im E/\Delta)=(0.209,0.894)$ and $(0.208,0.816)$, respectively. In general, the most populated clusters lie at $2\Delta/\sqrt k$ with integer $k\geq4$, and at half these values on the lower branch. The diffuse background between the clusters stems from lattices whose loops share bonds, and is what Eq.~\eqref{eq:poisson} misses at $p=0.5$ in Fig.~\ref{fig:dilution}(a).

\subsubsection{Strong non-Hermiticity}
Strong non-Hermiticity sorts the lattices differently, as shown for $r=3$ in Fig.~\ref{fig:grid}. Loops with a reversed arrow no longer compete, and their branch disappears. The surviving single loops arrange into a grid rather than along a diagonal [Fig.~\ref{fig:grid}(a)]. Its rows are set by the number of bonds that link the loop to the rest of the lattice, each of which lowers the growth rate by a few percent as in the exact solution of Appendix~\ref{sec:appdangling}, while its columns are set by the number of outside sites that the steady state reaches [Fig.~\ref{fig:grid}(b)]. Above them, a new branch appears from two loops that share a bond [Fig.~\ref{fig:grid}(c)], which grow faster than $\Delta$ and reach up to $1.18\Delta$. Tellingly, this same composite is inert at $r=1.01$, as its $H_H$ has the six non-degenerate eigenvalues $\pm1$ and $\pm1\pm\sqrt2$, such that Eq.~\eqref{eq:degenerate} gives no growth. By contrast, the $3\times3$ block of four plaquettes, which does possess a degenerate level, reaches $\sqrt2\Delta$ at both values of $r$. Composites thus enter through the collisions of Table~\ref{tab:regimes}, which only a sufficiently strong non-Hermiticity can drive. To our knowledge, such hierarchical self-sorting of disorder has no analogue in Hermitian quantum percolation or in clean non-Hermitian lattices.

\begin{figure}
    \centering
    \includegraphics[width=0.84\linewidth]{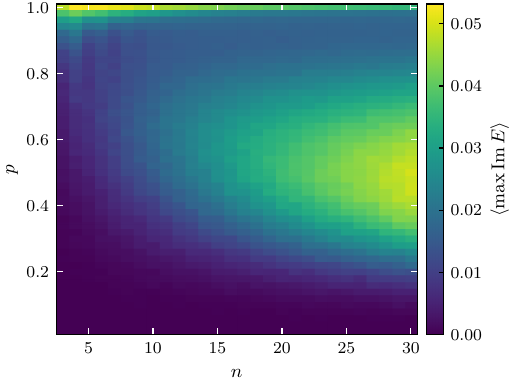}
    \caption{\textbf{Absence of a thermodynamic limit.} Growth rate $\langle\max\Im E\rangle$, i.e., the largest imaginary part of the spectrum averaged over lattices, versus linear size $n$ of the $n\times n$ lattice and bond probability $p$, revealing that it keeps increasing with $n$ for every $p<1$, as larger lattices host rarer and better amplifying loops. The onset of amplification recedes towards small $p$ in the manner of the amplification threshold $p_a\propto n^{-1/2}$, at which the first amplifying loop appears, indicating that an infinite lattice amplifies at any $p>0$. Only the intact lattice ($p=1$, top row) does not grow with $n$. Parameters used are $r=1.05$ and 2000 lattices per point.}
    \label{fig:size}
\end{figure}

\subsection{Absence of a thermodynamic limit}\label{sec:size}
An intensive spectral property is ordinarily expected to converge as a system grows. The growth rate of non-Hermitian percolation does not [Fig.~\ref{fig:size}]: For every $p<1$, $\langle\max\Im E\rangle$ keeps increasing with $n$. This is because the growth rate is an extreme value, as a larger lattice hosts more loops, and hence rarer and better amplifying ones, which Eq.~\eqref{eq:poisson} makes explicit through $\Lambda\propto(n-1)^2$. The onset of amplification in Fig.~\ref{fig:size} indeed recedes towards small $p$ in the manner of Eq.~\eqref{eq:pa}.

Reaching the top of the ladder, where a bare circulating plaquette grows at the full rate $\Delta$, requires $n\gtrsim\sqrt8/[p^2(1-p)^4]$, e.g., $n\approx130$ at $p=0.3$ (Appendix~\ref{sec:appthreshold}). Beyond $\Delta$, the growth rate creeps up logarithmically with $n$, as expected for the maximum of many nearly independent contributions~\cite{majumdar2020}. Curiously, it is only at $p=1$, where no bond is missing, that the growth rate instead decreases slowly with $n$ [top row of Fig.~\ref{fig:size}].

This drift cannot continue indefinitely in view of the bound of Eq.~\eqref{eq:bendixson}. Yet approaching $2\Delta$ requires rare regions that are large, fully occupied and favourably oriented, which are exponentially unlikely, such that any convergence is logarithmically slow. Such dominance by rare regions is reminiscent of Griffiths effects~\cite{griffiths1969,vojta2006,vojta2019} and Lifshitz tails~\cite{lifshitz1964}, and of stochasitically amplified lasers, in which rare closed paths of the disorder likewise select the highest gain  lasing mode~\cite{cao1999,apalkov2002,wiersma2008}. The size dependence found here is fundamentally distinct from that of the critical NHSE~\cite{li2020critical,yokomizo2021,rafi2022,qin2023,yang2026switch}, of the scale-free accumulation at impurities and boundaries~\cite{li2021impurity,guo2021,xue2022burst,li2023scalefree,li2026accretion,liu2026impurity} and of the skin criticality that random bond orientations induce in an undiluted lattice~\cite{cheng2025}. Here it is instead statistical, with the growth of a large lattice decided by its rarest region rather than by its typical neighbourhood.


\section{Discussion}\label{sec:discussion}
This work lays the foundations of non-Hermitian percolation, and reveals that the physics of randomly connected non-reciprocal media lies far beyond the mere superposition of percolation and the NHSE. Specifically, the growth rate of the dominant state ignores the percolation threshold altogether, sets in at an amplification threshold of a fundamentally different kind that vanishes as $n^{-1/2}$ [Eq.~\eqref{eq:pa}], and peaks near half filling at about $\Delta/2$. Such behavior is in stark contrast to passive percolation, where additional bonds can only help, and to the usual NHSE, where additional aligned non-reciprocity only pumps harder.

Underlying all of these is a single principle, namely that amplification requires degeneracy. It explains why passive branches, which cannot amplify, quantize the growth rate into a ladder [Eq.~\eqref{eq:dressed}] and can switch off a perfect loop [Eq.~\eqref{eq:rcrit}], and why dense lattices are almost inert until their levels collide [Eq.~\eqref{eq:pair}] and Fig.~\ref{fig:regimemap}]. Crucially, the resulting theory is predictive: Dressed loops, pair collisions and mean-field mixing contain no fitting parameter, and only the exactly degenerate modes must be evaluated for each lattice [Table~\ref{tab:regimes}]. Together, these findings establish degeneracy, rather than connectivity, as the principle that organizes percolation in non-reciprocal media, and go far beyond the established picture in which disorder merely competes with the NHSE.

These results also bear on design, since a single dangling coupler can silence an amplifying loop while half-diluted networks amplify the most. The robustness of non-reciprocal amplifiers and sensors~\cite{budich2020,mcdonald2020,wanjura2020,konye2024,parto2025} against fabrication defects is hence far subtler than a count of working couplers would suggest. Conversely, dangling sites offer a means of switching amplification on and off by adding or removing one coupler, and the ladder of Eq.~\eqref{eq:dressed} a means of setting its rate in discrete steps. As the model relies only on non-reciprocal couplings with random orientations, these conclusions are platform-agnostic.

Non-Hermitian percolation raises at least as many questions as it answers, notably whether the amplification threshold and the ladder persist for site dilution and in three dimensions, where non-Hermitian disorder drives true Anderson transitions~\cite{huang2020,luo2021,kawabata2021}. A net imbalance of the arrows would moreover let non-Hermitian percolation compete with the NHSE~\cite{zhang2022universal,wang2023gdse}. It should also be fruitful to follow the growth into the nonlinear~\cite{wang2025nonlinear,kawabata2025hopf}, interacting~\cite{shen2022clusters} and non-reciprocally interacting~\cite{fruchart2021} regimes, and to extend dressed loops to fractal, tree-like and hyperbolic geometries~\cite{manna2023,sun2024bethe,hu2024hyperbolic,hamanaka2026} and to sparse directed networks~\cite{metz2011,neri2020,han2024}. More broadly, whereas classical percolation asks whether a random medium connects and quantum percolation whether its eigenstates extend, non-Hermitian percolation seeks to uncover the amplification of these random media. Our work thereby opens up a new and lively field, in which the oldest models of disorder acquire a qualitatively new and rich observable.

\section{Conflict of interest}
The authors declare that they have no conflict of interest.
\section{Acknowledgements}
We acknowledge support from the Singapore Ministry of Education Academic Research Fund Tier 2 under grant nos. MOE-T2EP50224-0007 and MOE- T2EP50224-0021. J.~W.~Tan acknowledges support from the National Quantum Scholarships Scheme (Master) Scholarship of the National Quantum Office Singapore.

\bibliographystyle{ieeetr}

\bibliography{ref}	
\clearpage
\appendix

\section{Numerical methods}\label{sec:numerics}
This appendix specifies how the data of Figs.~\ref{fig:rules}--\ref{fig:size} of the main text were obtained. All spectra and steady states are computed by exact diagonalization of Eq.~\eqref{eq:H} on $n\times n$ square lattices under OBCs, with every bond present with probability $p$ and oriented either way with probability $1/2$. The steady state is the right eigenvector of the eigenvalue with the largest imaginary part, normalized to $\sum_i|\psi_i|^2=1$. 

The honeycomb and kagome lattices are treated under periodic boundary conditions (PBCs), as detailed in Appendix~\ref{sec:supmatlowp}. The small clusters quoted in Secs.~\ref{sec:dilute} and \ref{sec:ladder} of the main text, i.e., loops dressed by chains and forks, two plaquettes sharing a bond and the $3\times3$ block, were diagonalized exactly for all arrow configurations. 

In Fig.~\ref{fig:rules}, the tree of (a) is a random spanning tree of the $10\times10$ lattice, obtained by adding bonds in random order unless they close a loop, (c1) shows the lattice closest to the ensemble medians of (c2), which uses the same $300$ arrow realizations at every $r$, and (d1) shows one lattice drawn without selection. Non-Hermitian percolation is not to be confused with directed percolation~\cite{hinrichsen2000}, a classical process with strictly one-way bonds, since here every bond conducts both ways and it is the amplitudes that differ.

\section{Derivations for dilute lattices}\label{sec:supmatlowp}
This appendix derives the results of Sec.~\ref{sec:dilute} of the main text, which give the black curve in Fig.~\ref{fig:dilution}(a) and underlie the ladder of Fig.~\ref{fig:ladder}. It follows the order of the main text, from the dressed-loop formula (Appendix~\ref{sec:appdressed}) and the leaked weights (Appendix~\ref{sec:appweights}) to the exact solution of a loop with one dangling site (Appendix~\ref{sec:appdangling}), the sampling of random trees (Appendix~\ref{sec:appsampling}) and the amplification threshold (Appendix~\ref{sec:appthreshold}).

In the dilute limit, the majority of $\max\Im E$ states are formed by single loops that may be dressed by tree like attachments. To a good approximation, since $p$ is low, we approximate each plaquette as independent, and compute the distribution of their $\Im E$ separately. Naively, given a single loop on the square lattice, either we can have all 4 bonds pointing in a single direction, or we can have one of them point in the opposite direction. Thus, we have $\Im E = \Delta$ with probability $2 / 16$ and $\Im E = \Delta / 2$ with probability $8 / 16$.

However, this does not capture the full story. In reality, these loops are dressed by vertices that may hang off it. Since $p$ is low, we will assume that it is dressed only by trees, and does not have any other loops. Additionally, we will ignore any long range connectivity, imagining instead that each vertex has Bethe lattices hanging off it as pictured in Fig.~\ref{fig:regime1}(a), where each bond may be included or removed with probability $p$.

\subsection{Dressed-loop formula}\label{sec:appdressed}
This subsection derives the growth rate of a dressed loop, Eq.~\eqref{eq:dressed} of Sec.~\ref{sec:dilute}, from degenerate perturbation theory at a general energy $E$.

On the trees, we perform a gauge transformation, scaling each site by $\psi_i \mapsto r^{h_i}\psi_i$, where $h_i$ is the difference between the numbers of bonds crossed along the arrow and the number of bonds crossed against it, i.e. the net amplification. This is similar to the gauge transformation turning the Hatano-Nelson model under open boundary conditions to a Hermitian chain.

Thus the Hamiltonian of the tree is entirely Hermitian. We split the Hamiltonian into tree ($t$), ring ($r$) and tree-ring coupling terms ($tr$). Since the ring is the only non-Hermitian part, we split it into its Hermitian ($H$) and anti-Hermitian ($AH$) components.
\begin{equation}
	H = H_{t} + H_{tr} + H_{r,H} + H_{r, AH} \eqqcolon H_0 + H_{r,AH}
\end{equation}
We will treat the nonhermiticity $H_\text{r,AH}$ as a perturbation, and apply degenerate perturbation theory. To apply degenerate perturbation theory, we must project $H_\text{r,AH}$ onto the degenerate subspace corresponding to the eigenvalue $E$. In general, we will seek subspaces with a high degeneracy, as the eigenvalues will have a high change under perturbation. However, we will construct the projector for the general case anyway. 

We begin by writing the Hermitian unperturbed Hamiltonian in block form:
\begin{equation}
	H_0 = \begin{pmatrix} H_{r,H} & H_{tr} \\ H_{tr}^\dagger & H_{t} \end{pmatrix} 
\end{equation}
We can then eliminate the tree in a Schur complement form. Defining $P_{r}$ to be the projector onto the ring, we have
\begin{equation}
	P_{r} \frac{1}{z - H_0}P_{r} = \frac{1}{z - H_{r,H} - \Sigma(z)}
\end{equation}
where the self-energy $\Sigma(z)$ is given by the formula
\begin{equation}
	\Sigma(z) = H_{tr}\frac{1}{z - H_{t}}H_{tr}^\dagger
\end{equation}
Notably, since the different trees are disjoint, $\Sigma(z)$ is diagonal, as $H_{t}$ does not connect trees that are connected to different vertices in the loop.

Concretely, for each vertex $j$ in the loop r, the self-energy is given by
 \begin{equation}
	 \Sigma_j(z) = \sum_{y\in\text{child}(j)}G_y
\end{equation}
where $G_y$ is the Green's function of the child $y$ in the tree Hilbert space only. This Green's function can be computed recursively. Given a site $x$ in the tree, its Green's function is given by
\begin{equation}\label{eq:childgf}
	G_x(z) = \frac{1}{z - \sum_{y\in\text{child}(x)} G_y(z) }
\end{equation}
In particular, for a leaf with no children, we have $G(z) = 1 / z$.

Given a Green's function, we can then compute the ring-ring block of the projector onto the eigenspace $P_{E,rr}$:
\begin{equation}
	P_\text{E,rr} = \lim_{\eta\to 0^+} i\eta\left( E+i\eta - H_{r,H} -\Sigma(E+i\eta) \right)^{-1} 
\end{equation}
Now, we perform 1st order perturbation theory in $H_{r,AH}$ to get
\begin{equation}
	\Im E = \max |\operatorname{eig}(H_{r,AH}P_{E,rr})|
\end{equation}
For generality, let us write $H_{r,AH}$ for a loop of length $L_\text{loop}$. Suppose that the loop has $N_\text{cw}$ bonds pointing clockwise and $N_\text{ccw}$ bonds pointing anticlockwise. Then, antisymmetrizing it by taking $H_{r,AH} = (H_r - H_r^\dagger)/2$ gives each arrow a strength of $\pm (r - 1 / r) / 2$. Performing a gauge transformation to make the amplification symmetric shows 
\begin{equation}
	H_{r,AH}\simeq \frac{\Delta}{2}\frac{N_\text{cw}-N_\text{ccw}}{L_\text{loop}}C
\end{equation}
where $C$ is the antisymmetric circulation matrix, containing a $+1$ when connecting two sites in a clockwise manner and $-1$ when connecting them in an anticlockwise manner.

Putting these equations together yields
\begin{equation}\label{eq:appendixloops}
	\frac{\Im E}{\Delta} = \frac{|N_\text{cw}-N_\text{ccw}|}{L_\text{loop}}\frac{\max|\operatorname{eig}(CP_{E,rr})|}{2}
\end{equation}

At a zero mode, $E=0$, the ring-ring block of the projector is spanned by the two sublattice modes of Eq.~\eqref{eq:zeromodes}, restricted to the loop and divided by their squared norms $2+a_\bullet$ and $2+a_\circ$ on the dressed loop. The circulation matrix couples them with strength $4$, such that $\max|\operatorname{eig}(CP_{E,rr})|=4/\sqrt{(2+a_\bullet)(2+a_\circ)}$ and the above expression reduces to Eq.~\eqref{eq:dressed}, with the factor $|N_\text{cw}-N_\text{ccw}|/L_\text{loop}=1/2$ halving the growth rate of a plaquette with one reversed arrow.

\subsection{Leaked weights on the square lattice}\label{sec:appweights}
This subsection derives the leaked weights $a_\bullet$ and $a_\circ$ that enter Eq.~\eqref{eq:dressed}, and the growth rates quoted in Sec.~\ref{sec:dilute} for a forked branch and for chains. Among all solutions of the zero-mode condition, Eq.~\eqref{eq:constraint}, the one of smallest norm couples most strongly to the loop. Writing the weight of the subtree rooted at the black site $g$ as $W_g\psi_g^2$ and that of the subtree hanging from the white site $d$ as $C_d\psi_g^2$, we minimize $\sum_{g'}W_{g'}\psi_{g'}^2$ under Eq.~\eqref{eq:constraint}. A Lagrange multiplier gives $\psi_{g'}\propto1/W_{g'}$, and hence the recursion
\begin{equation}\label{eq:recursion}
    W_g=1+\sum_{d\in\text{child}(g)}C_d,\qquad \frac1{C_d}=\sum_{g'\in\text{child}(d)}\frac1{W_{g'}},
\end{equation}
which is iterated from the leaves, where $W_g=1$, towards the loop. The weight $a_\bullet$ is the sum of $C_d$ over the white tree sites attached to the two black sites of the loop, and $a_\circ$ follows by exchanging the two colours.

Three cases illustrate Eq.~\eqref{eq:recursion}. A two-site chain has $C_d=1$ and hence a growth rate $2\Delta/\sqrt6$. A forked branch, in which $d$ has two children, has $C_d=1/2$ and a growth rate $2\Delta/\sqrt5$. A chain of even length $2m$ has $C_d=m$, giving $2\Delta/\sqrt{4+2m}$, which we have confirmed to four digits by exact diagonalization for $m\leq3$. A white leaf, finally, has no children, such that $C_d\to\infty$ and the zero mode is lost (Appendix~\ref{sec:appdangling}).

Equation~\eqref{eq:recursion} is the zero-energy limit of the recursion for the Green's functions, Eq.~\eqref{eq:childgf}. Writing $G_g\simeq1/(W_gz)$ on the black and $G_d\simeq-C_dz$ on the white tree sites, the latter reduces to the former for $z\to0$.

This method relies on the bipartite nature of the square lattice and that the degenerate loop states lie at $E=0$, significantly simplifying the recursion and allowing for easy interpretations of the quantities $a_\bullet$ and $a_\circ$. Additionally, it is numerically easier to implement, not requiring any extrapolation $\eta\to 0^+$.

However, it does not generalise easily to the kagome or honeycomb lattices, where instead we must fall back on Eq.~\eqref{eq:appendixloops}. 

\subsection{Exact solution of a loop with one dangling site}\label{sec:appdangling}
This subsection derives Eq.~\eqref{eq:rcrit} of Sec.~\ref{sec:dilute}, i.e., the non-reciprocity below which a single dangling site switches off a circulating plaquette exactly. The circulating plaquette has the eigenvalues $\pm s$ and $\pm i\Delta$ with $s=r+1/r$, each with weight $1/4$ on every site, such that its Green's function at the attachment site is $G(E)=\frac E2\left[(E^2-s^2)^{-1}+(E^2+\Delta^2)^{-1}\right]$. The dangling site couples with the amplitudes $r$ and $1/r$, whose product is unity, and eliminating it gives $E=G(E)$. Besides $E=0$, and using $s^2-\Delta^2=4$ and $s\Delta=r^2-r^{-2}$, the eigenvalues obey
\begin{equation}\label{eq:dangling}
    E^4-5E^2+2-\left(r^2-r^{-2}\right)^2=0,
\end{equation}
whose roots $E^2=\frac12\big[5\pm\sqrt{17+4(r^2-r^{-2})^2}\big]$ are both positive as long as $(r^2-r^{-2})^2<2$, which is Eq.~\eqref{eq:rcrit}. Above this value, $\max\Im E=\big\{\frac12\big[\sqrt{17+4(r^2-r^{-2})^2}-5\big]\big\}^{1/2}$, which reaches $2.57$ at $r=3$, slightly below $\Delta=2.67$. A loop with one reversed arrow obeys the same equation with $r\to\sqrt r$, and attached chains of odd length $3$, $5$ and $9$ switch off a circulating loop up to $r\approx1.27$, $1.22$ and $1.17$, respectively.

\subsection{Sampling random trees}\label{sec:appsampling}
This subsection specifies how the distribution of the leaked weights, and hence $\Lambda(x)$ in Eq.~\eqref{eq:poisson} of Sec.~\ref{sec:dilute}, is sampled to give the black curve in Fig.~\ref{fig:dilution}(a).
\begin{figure}
	\includegraphics{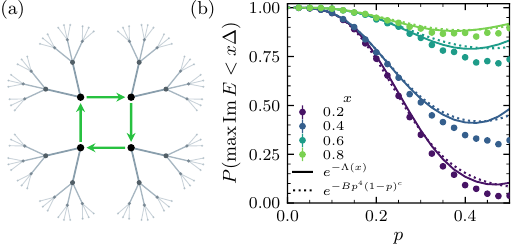}
	\caption{Theoretical prediction of the low $p$ system. (a) Each plaquette is modelled as a single loop with an infinite tree appended to it, where each bond is included with probability $p$. (b) The resulting population dynamics is used to predict the distribution of $\max\Im E$, which is compared to the exact diagonalisation results here.}
	\label{fig:regime1}
\end{figure}
\begin{figure*}
	\includegraphics{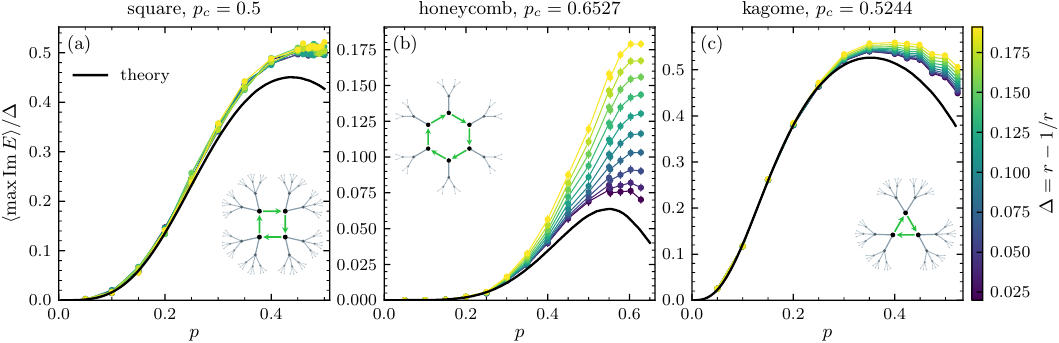}
	\caption{$\langle\max\Im E\rangle/\Delta$ against $p$ below the percolation threshold for $r = 1.01, \dots, 1.1$ (colour, $\Delta = r - 1/r$) on the (a) square (open $30\times 30$), (b) honeycomb (periodic, $L = 20$) and (c) kagome (periodic, $L = 17$) lattices, from exact diagonalisation of 2000 lattices per point. The dressed-loop theory (black) is first order in $\Delta$ and therefore the same for every $\Delta$.}
	\label{fig:lowpdelta}
\end{figure*}
We can compute the distribution of Green's functions numerically by a population dynamics simulation: First, we prepare a population of leaves initialized to $G(z) = 1 / z$. Then, we prepare a new population by choosing 3 samples randomly from the previous population, with a probability $p$ of being included, and then evaluating Eq.~\eqref{eq:childgf}. Thus, by sampling $P_{E,rr}$ using the population dynamics, it is possible for us to find the distribution of $\Im E$.

Lastly, since a single lattice consists of more than one plaquette, we model the distribution of the ensemble with many plaquettes using Poisson statistics. Define
\begin{equation}
	\Lambda(x) = \langle\text{number of loops with }\Im E > x\Delta\rangle
\end{equation}
The probability that $\max\Im E < x\Delta$ is the probability that no loop exceeds $x\Delta$. This follows from Poisson statistics:
\begin{equation}
	P(\max\Im E < x\Delta) = e^{-\Lambda(x)}
\end{equation}
Then the expectation value of $\max \Im E$ follows directly from the cumulative distribution:
\begin{equation}
	\frac{\langle \max\Im E\rangle}{\Delta}=\int_0^1 \left( 1-e^{-\Lambda(x)} \right) \dd{x}
\end{equation}
The cumulative distribution function $P(\max\Im E<x\Delta)$ is shown in Fig.~\ref{fig:regime1}(b), exhibiting an excellent agreement with the results from exact diagonalisation at low $p$.

Essentially, by replacing the lattice with an ensemble of uncorrelated loops, we have reduced the problem to that of a single loop. Furthermore, by assuming that each vertex only has disconnected trees tied to it, the problem becomes tractable, as the trees can be treated recursively and converge to an easily computable distribution for the self-energy.

To show the generality of this model, we extend it to the honeycomb and kagome lattices. To avoid edge modes arising from different truncation of the boundaries, such as zigzag and armchair truncations of the honeycomb lattice, we apply periodic boundary conditions. Below the percolation threshold, this is irrelevant as the clusters will not be large enough to detect boundaries anyway. We show the results in Fig.~\ref{fig:lowpdelta}.

For low $p$, the main contribution is a non-Hermitian perturbation on the individual loops dressed by the trees, and thus $\Im E$ is linear in $\Delta$. Generally, the model fits the worst for the honeycomb lattice. Since the main amplification loop in the honeycomb lattice is the hexagon, the probability of forming a loop is $p^6$. Thus, the $\max\Im E$ predicted to leading order is lower, and higher order effects take over earlier, splitting the curves.

In the square lattice, the main loop is formed by 4 bonds, and the main loop is 3 bonds in the kagome lattice. This explains the hierarchy of the accuracy of the prediction --- the kagome is the most accurate, followed by the square lattice and finally the honeycomb lattice.

\subsection{Bare-loop limit and amplification threshold}\label{sec:appthreshold}
This subsection derives the bare-loop limit quoted below Eq.~\eqref{eq:poisson}, the amplification threshold of Eq.~\eqref{eq:pa} and the size estimate used in Sec.~\ref{sec:size}. In the limit $p\to0$, almost all loops are bare. A plaquette is present with probability $p^4$, and of its $16$ arrow configurations $2$ circulate fully and $8$ have one reversed arrow, with the growth rates $\Delta$ and about $\Delta/2$ [Eq.~\eqref{eq:ring}]. With $(n-1)^2$ plaquettes, the mean number of loops that grow faster than $x\Delta$ is $\Lambda(x)=\frac58(n-1)^2p^4$ for $x<1/2$ and $\frac18(n-1)^2p^4$ for $1/2\leq x<1$, and Eq.~\eqref{eq:poisson} integrates to
\begin{equation}\label{eq:bare}
    \frac{\langle\max\Im E\rangle}{\Delta}\simeq1-\frac12\left[e^{-5(n-1)^2p^4/8}+e^{-(n-1)^2p^4/8}\right].
\end{equation}
A lattice amplifies at all with probability $1-e^{-\Lambda(0)}$, and setting $\Lambda(0)=1$ gives $p_a=(8/5)^{1/4}(n-1)^{-1/2}$, i.e., Eq.~\eqref{eq:pa} for large $n$. At finite $p$, an interior plaquette remains bare only if its eight outward bonds are all absent, i.e., with probability $(1-p)^8$. Bare circulating plaquettes, which grow at the full rate $\Delta$, hence occur on average $\frac18(n-1)^2p^4(1-p)^8$ times, and at least one of them is expected once $n\gtrsim\sqrt8/[p^2(1-p)^4]$, which is the estimate quoted in Sec.~\ref{sec:size}.

\section{Derivations for dense lattices}\label{sec:highp}
This appendix derives the three predictions of Sec.~\ref{sec:dense} of the main text for the regime of colliding levels, Eqs.~\eqref{eq:degenerate}, \eqref{eq:pair} and \eqref{eq:meanfield}, the largest of which gives the thick lines in Fig.~\ref{fig:dilution}(a) and the entries of Table~\ref{tab:regimes}. Here and below, $N_\text{sites}=n^2$ denotes the number of sites.

Each of the three approaches models a different mechanism for producing a large $\Im E$ state. Since the mechanisms are different, we will run all 3 of them for each parameter, and as our prediction we take the mechanism that chooses the maximum value. 

The relative errors of these predictions are shown in Fig.~\ref{fig:errormaps}, along with the dominant mechanism at that point. We will discuss the trends in each of the methods.

\subsection{Hermitian and anti-Hermitian parts}\label{sec:appdecomp}
This subsection recalls the decomposition of Eq.~\eqref{eq:decomp}, on which all mechanisms of Sec.~\ref{sec:dense} build.

We propose 3 different mechanisms for the high $p$ regime: Degenerate modes, pair collisions and mean-field mixing. In all of them, we will employ the Hermitian-antihermitian decomposition as in the previous section:
\begin{align}
	H &= \frac{H+H^\dagger}{2} + \frac{H-H^\dagger}{2}\\
    &\eqqcolon tH_H + \frac{\Delta}{2}H_{AH},\qquad t = \frac 12 \left(r + \frac 1r\right)
\end{align}
The prefactors in front of $H_H$ is chosen such that $H_H$ only has elements 1 and 0. Where two sites are not nearest neighbours, $H_H$ has an element of 0; where they are nearest neighbours, $H_H$ may have an element 1, depending on the percolation probability. $H_{AH}$ is similar, but now the nonzero elements may take values $\pm 1$, with a value of $+1$ being in the direction of the bond and $-1$ being in the reverse direction.

\subsection{Density of states of the Hermitian part}\label{subsec:hermpercolation}
This subsection derives the density of states $\rho_H$ of the Hermitian part, which is the common input of the pair collisions and of the mean-field mixing in Sec.~\ref{sec:dense} [Table~\ref{tab:regimes}].
\begin{figure}
	\includegraphics{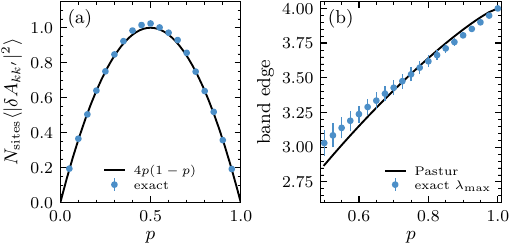}
	\caption{Hermitian percolation $H_H$ on the periodic $30\times 30$ square lattice. (a) Variance of the matrix elements $\delta A_{kk'}$ between Bloch states at the band centre ($\varepsilon_k = \varepsilon_{k'} = 0$, $k\neq k'$), mean $\pm$ standard error over 50 lattices, against the prediction $4p(1-p)/N_\text{sites}$ of Eq.~\eqref{eq:dAvar}, which has no free parameters. (b) Band edge: the largest eigenvalue of $H_H$ from exact diagonalisation (mean $\pm$ standard deviation over 100 lattices) against the edge of $\rho_H$ from Pastur's equation, Eq.~\eqref{eq:hermdos}.}
	\label{fig:hermitianpercolation}
\end{figure}
\begin{figure*}
	\includegraphics{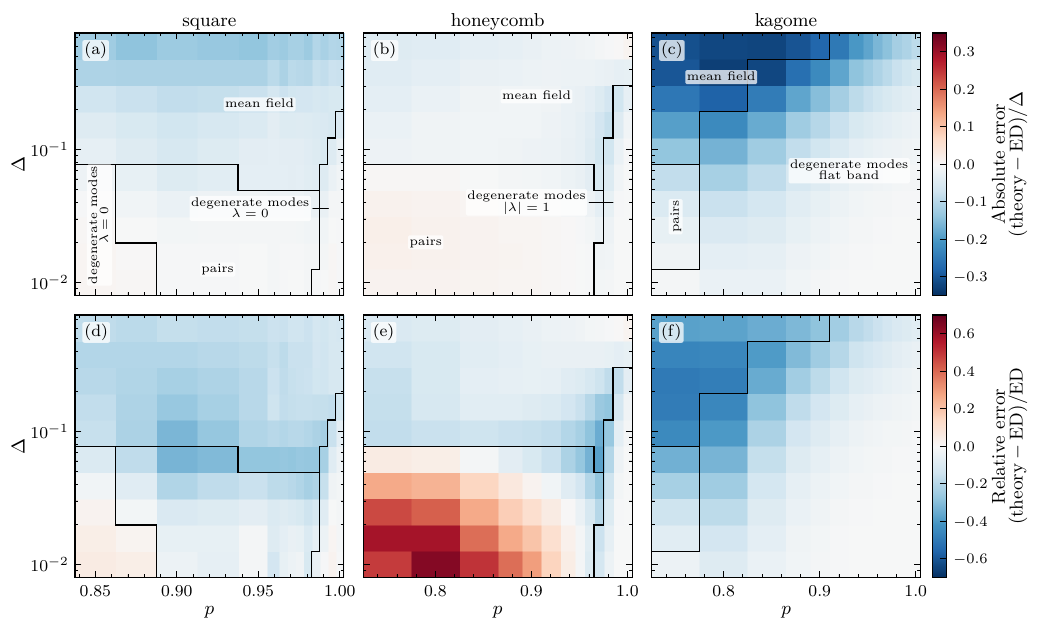}
	\caption{Comparison between the combined theoretical model and exact diagonalisation (ED). The absolute error (top) and relative error (bottom) are shown for the square, honeycomb, and kagome lattices.}
	\label{fig:errormaps}
\end{figure*}
As a prerequisite for the pair collisions and mean-field mixing, we will need to approximate the density of states of the Hermitian part of the Hamiltonian $H_H$.
\begin{equation}
	H_H = p A_0 + \delta A
\end{equation}
Here, $A_0$ is the adjacency matrix of the clean square lattice without any percolation, and $\delta A$ is a stochastic square lattice, where each element is $1 - p$ with probability $p$, or $-p$ with probability $1-p$. In this way, we have turned the Hermitian percolation problem into a Hermitian clean square lattice perturbed with elements $\delta A$.

The eigenstates of $A_0$ are Bloch wavefunctions $k$. We transform $\delta A$ into the eigenbasis of $A_0$. The matrix elements are
\begin{align}
	\delta A_{kk'} &= \mel{k}{\delta A}{k'}\\
		      &= \sum_{i,j}\langle k\rvert i\rangle\!\langle i\lvert \delta A \rvert j \rangle\!\langle j\rvert k'\rangle \\
		      &= \sum_{(i,j)} \psi^*_{k}(i)\psi_{k'}(j)\delta A_{ij} 
\end{align}
where we use $(i,j) $ to denote all neighbouring sites. This yields the following expression
\begin{equation}
	|\delta A_{kk'}|^2=\sum_{(i,j)(i',j')} \psi^*_{k}(i)\psi_{k'}(j) \delta A_{ij} \psi_{k}(i')\psi^*_{k'}(j')\delta A_{i'j'}
\end{equation}
Now we compute the variance. The expectation value of the position space matrix elements can be computed easily:
\begin{align}
	\langle\delta A_{ij}\rangle &= p(1-p)-(1-p)p = 0 \\
	\langle\delta A_{ij}^2\rangle &= (1-p)^2 p + (-p)^2(1-p) =p(1-p)
\end{align}
Unless $(i',j') = (i,j)$ or $(j,i)$, the matrix elements $\delta A_{ij}$ and $\delta A_{i'j'}$ are independent with zero expectation value, and thus averaging $|\delta A_{kk'}|^2$ causes that term to vanish. We then compute
\begin{align}
	\frac{\langle|\delta A_{kk'}|^2\rangle}{p(1-p)} &= \sum_{(i,j)}\psi^*_{k}(i)\psi_{k'}(j)\psi_{k}(i)\psi^*_{k'}(j) \nonumber\\
					  &\quad + \psi^*_{k}(i)\psi_{k'}(j)\psi_{k}(j)\psi^*_{k'}(i) \\
					  &= \sum_{\langle i,j\rangle} |\psi_{k}(i)|^2|\psi_{k'}(j)|^2 + |\psi_{k}(j)|^2|\psi_{k'}(i)|^2 \nonumber\\
					  &\quad +2\operatorname{Re}\bigl[\psi^*_{k}(i)\psi_{k'}(j)\psi_{k}(j)\psi^*_{k'}(i)\bigr]
\end{align}

Now, we can simplify this using the properties of the Bloch states, $\psi_k(i) = e^{i k\cdot r_i}/\sqrt{N_\text{sites}}$, which have
$|\psi_k(i)|^2 = 1/N_\text{sites}$ on every site. The first two terms therefore give $2/N_\text{sites}^2$ per bond. In the cross term the
position dependence cancels except for the bond vector $r_j - r_i$,
\begin{equation}
	\psi^*_{k}(i)\psi_{k'}(j)\psi_{k}(j)\psi^*_{k'}(i) = \frac{1}{N_\text{sites}^2} e^{i(k+k')\cdot(r_j - r_i)} ,
\end{equation}
so its real part is $\cos\bigl((k+k')\cdot(r_j - r_i)\bigr)/N_\text{sites}^2$. Every bond thus contributes $2[1 + \cos((k+k')\cdot(r_j - r_i))]/N_\text{sites}^2$, and
\begin{equation}\label{eq:variance}
	\langle |\delta A_{kk'}|^2\rangle = \frac{2p(1-p)}{N_\text{sites}}\left[ 2 + \cos(k_x + k'_x) + \cos(k_y + k'_y) \right] ,
\end{equation}
In the future, we will end up averaging this expression over all pairs $k,k'$ taken from the energy shells $\varepsilon$ and $\varepsilon'$, and thus we preemptively compute this. The energy of $k$ in the clean lattice is $\varepsilon_k=2(\cos k_x + \cos k_y)$. Since the Brillouin zone is symmetric under swapping $k_x$ and $k_y$, we find that $\langle \cos k_x\rangle_{\varepsilon}=\varepsilon / 4$. By time reversal symmetry, $\langle  \sin k_x\rangle_{\varepsilon}=0$.

Substituting this in to expand Eq.~\eqref{eq:variance}, we find that $\langle\cos(k_x + k'_x)\rangle = \varepsilon\varepsilon'/16$ and
\begin{equation}\label{eq:dAvar}
        \langle |\delta A_{kk'}|^2\rangle = \frac{4p(1-p)}{N_\text{sites}}\left[ 1 + \frac{\varepsilon \varepsilon'}{16} \right] .
\end{equation}
Thus we replace $\delta A_{kk'}$ with a random matrix, such that each element is a complex variable with 0 mean and variance given by Eq.~\eqref{eq:dAvar}. The density of states can be computed using results proven in \cite{pastur1972}. The exact distribution of the elements $\delta A_{kk'}$ is irrelevant, as long as it satisfies certain regularity conditions. Approximating the variance to be uniform at $4p(1-p)/N_\text{sites}$, the full Green's function $G(z) = \frac{1}{N_\text{sites}}\Tr(z - H_H)^{-1}$ is given by
\begin{align}
	G(z) &= G_0(z - 4p(1-p)G(z)),\label{eq:pastur}\\
	G_0(z) &= \frac{1}{N_\text{sites}}\Tr(z - pA_0)^{-1}
\end{align}
Solving this equation iteratively yields the Green's function of Hermitian percolation, from which we can determine the density of states as
\begin{equation}\label{eq:hermdos}
    \rho_H(\lambda) = -\frac{1}{\pi}\lim_{\eta\to 0^+}\Im G(\lambda+i\eta).
\end{equation}
The results for this are shown in Fig.~\ref{fig:hermitianpercolation}. Essentially, the density of states is well predicted, although the prediction begins to fail near singularities such as flat bands.
Dilution thus narrows the band to about $|\lambda|\leq4p$ and broadens its van Hove singularity at $\lambda=0$, as quoted in Sec.~\ref{sec:dense}.

\subsection{Degenerate modes}\label{sec:degenerate}
This subsection details how Eq.~\eqref{eq:degenerate} is evaluated for the exactly degenerate levels of Sec.~\ref{sec:dense}. On the intact lattice, the eigenvalues of $H_H$ are $2\cos[\pi a/(n+1)]+2\cos[\pi b/(n+1)]$ with $a,b=1,\dots,n$, and vanish for the $n$ combinations with $a+b=n+1$, which is the $n$-fold level at $E=0$ of Sec.~\ref{sec:condense}.
\begin{figure}
	\includegraphics{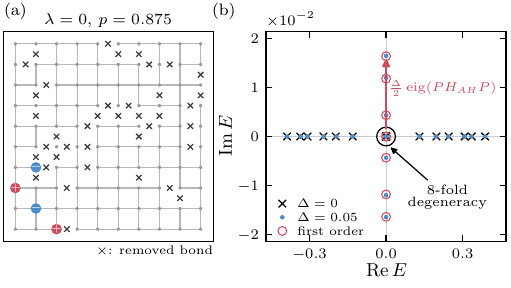}
	\caption{Degenerate modes on one open $10\times 10$ square lattice at $p = 0.875$. (a) One of the zero modes of $H_H$, localised at a corner formed by removed bonds ($\times$); red and blue mark the sign of the amplitude. (b) Spectrum near $E = 0$: the eigenvalues of $tH_H$ (black crosses), with an 8-fold degenerate level at $E = 0$, and of $H$ at $\Delta = 0.05$ (blue). The degenerate level splits along the imaginary axis as $\frac{\Delta}{2}\operatorname{eig}(PH_{AH}P)$; red circles show this first-order prediction.}
	\label{fig:degenerate}
\end{figure}
In general, degenerate modes are in abundance in most common lattices, with an abundance of them lying at Van Hove energy. However, in this setting, removal of bonds can destroy such degenerate modes.

In addition, it is possible for the lattice structure to form \emph{extra} degenerate modes. Most notably, this happens in the square lattice, where at lower $p$ corners and other types of structures may create zero modes by destructive interference.

By exact diagonalisation on the entire lattice, we can compute the projector $P$ onto the degenerate subspace. Then, we perform numerical perturbation theory:
\begin{equation}
    \Im E = \frac{\Delta}{2}\max|\operatorname{eig}(PH_{AH}P)|
\end{equation}
An example of this mechanism is shown in the square lattice in Fig.~\ref{fig:degenerate}. A zero mode is formed on the square lattice in (a). In total, there are 8 of these modes in the spectrum of $H_H$. Thus, when applying $H_{AH}$ perturbatively, they split up into a large $\Im E$. All other states do not split nearly as much.

This mechanism is dominant when there are already many degenerate modes. For example, at low $\Delta$ and high $p$, this is true for the square, honeycomb and kagome lattices, as they have a large degeneracy at full filling. For the square and honeycomb lattices, this is mainly due to the large number of states at van Hove filling. In the kagome lattice, on top of the van Hove energies, the kagome lattice also has a flat band.

The incredibly large density of states in the kagome flat band keeps the perturbation larger, as the increased number of states leads to a larger range for the projector $P$, and thus an on average increased operator norm of the projected operator $PH_{AH}P$.

On the square lattice, there is an additional regime where the degenerate mode mechanism dominates, that at low $p$ and $\Delta$. This occurs due to the sublattice symmetry of the square lattice. Since the square lattice has a checkerboard-like symmetry, it exhibits zero modes with alternating signs on a single sublattice that cancel out and vanish, such as the state pictured in Fig.~\ref{fig:degenerate}(a). Decreasing $p$ increases the propensity for these modes, as they tend to be local. This is not true for the honeycomb and kagome lattices --- thus, this mechanism does not again become dominant at low $p$ for them.

\subsection{Pair collisions}\label{sec:pairs}
This subsection derives the statistics of the pair collisions of Sec.~\ref{sec:dense}, whose growth rate is Eq.~\eqref{eq:pair}, together with the crossover to mean-field mixing.
\begin{figure}
	\includegraphics{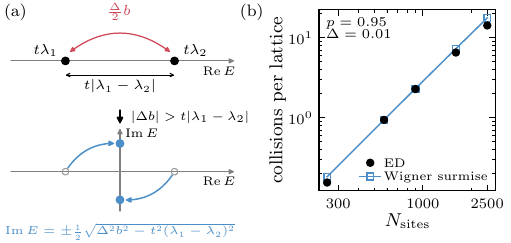}
	\caption{Pair collisions. (a) Two neighbouring levels $t\lambda_1$ and $t\lambda_2$ of $tH_H$, coupled by $\frac{\Delta}{2}b$, collide when $|\Delta b| > t|\lambda_1 - \lambda_2|$ and leave the real axis as a complex pair. (b) Number of collisions (complex pairs off the imaginary axis) per lattice against $N_\text{sites}$ on the open square lattice at $p = 0.95$, $\Delta = 0.01$: exact diagonalisation (ED) against the predicted number $\mathcal{N}(0)$ with Wigner-surmise level spacings.}
	\label{fig:pairs}
\end{figure}
Finally, we consider a semi-perturbative approach to the non-Hermitian Hamiltonian $H_{AH}$. Let us consider two eigenstates of $H_H$ that are nearby in energy, say with eigenvalues $\lambda_1$ and $\lambda_2$, as shown schematically in Fig~\ref{fig:pairs}(a). Then, we perturb them using $H_{AH}$, whose matrix element between them is $b$:
\begin{equation}
    H = t\begin{pmatrix}
        \lambda_1 & 0 \\ 0 & \lambda_2
    \end{pmatrix}+\frac{\Delta}{2}\begin{pmatrix}
        0 & b \\ -b & 0
    \end{pmatrix}
\end{equation}
The eigenvalues of this are
\begin{equation}
    E = \frac{t}{2}(\lambda_1+\lambda_2) \pm \frac 12\sqrt{t^2(\lambda_1-\lambda_2)^2 - \Delta^2 b^2}
\end{equation}
Thus, the eigenvalues have imaginary part
\begin{equation}\label{eq:pairpush}
    \Im E = \frac 12 \sqrt{\Delta^2 b^2 - t^2(\lambda_1-\lambda_2)^2}
\end{equation}
for $|\Delta b| > t|\lambda_1 - \lambda_2|$. This mechanism thus describes the collision between two almost degenerate states that are made to hybridise by the coupling $b$. To describe the distribution of $\Im E$, we need the distribution of $b$ and of $|\lambda_1-\lambda_2|$.

We will begin with $|\lambda_1-\lambda_2|$. The average gap is set by the density of states:
\begin{equation}
    \langle |\lambda_1-\lambda_2| \rangle = \frac{1}{N_\text{sites}\rho_H(\lambda)}
\end{equation}
where $\lambda_1$ and $\lambda_2$ are sufficiently near to $\lambda$ that the density of states is approximately constant. We will define the gap as
\begin{equation}
    |\lambda_1-\lambda_2|=\xi \langle |\lambda_1-\lambda_2|\rangle
\end{equation}
where we require $\langle \xi\rangle = 1$ for consistency. The distribution of $\xi$ is described by the \emph{Wigner surmise}
\begin{equation}
    P_\text{wigner}(\xi) = \frac{\pi\xi}{2}e^{-\pi\xi^2/4}
\end{equation}
Finally, since $b$ is essentially a matrix element of $H_{AH}$, we take it to be normally distributed with zero mean and an energy-dependent variance: 
\begin{equation}
    P_b(x) = \frac{1}{\sqrt{2\pi\sigma_b^2}}e^{-\frac{x^2}{2\sigma_b^2}},\quad\sigma_b(\lambda)^2 = \frac{4p}{N_\text{sites}}\left[1 - \frac{\lambda^2}{(4p)^2}\right]\label{eq:sigmab}
\end{equation}
A concrete calculation supporting this form will be given later in Eq.~\eqref{eq:varianceB}. Then, substituting in the probability distributions for $b$ and the gap $|\lambda_1-\lambda_2|$, we can compute the expected number of eigenstates with $\Im E>y$:
\begin{multline}\label{eq:paircount}
    \mathcal{N}(y)=\langle\text{number of eigenstates with }\Im E > y\rangle \\
    = N_\text{sites}\int_0^\infty \rho_H\dd{\lambda} \int_0^\infty P_\text{wigner}(\xi)\dd{\xi} \\
    \times\operatorname{erfc}\frac{\sqrt{2}\sqrt{y^2+(t\xi/2N_\text{sites}\rho_H)^2}}{\Delta\sigma_b}
\end{multline}
Finally, we convert this estimate to an estimate of $\langle\max\Im E\rangle$ by using Poisson statistics:
\begin{equation}
    \langle\max\Im E\rangle = \int_0^\infty \left[1 - e^{-\mathcal{N}(y)}\right]\dd{y}
\end{equation}
Due to the time reversal symmetry, all imaginary eigenvalues must arise from a degenerate pair of at least 2 eigenvalues. Mathematically, since the coefficients of the characteristic equation are real, the non-real eigenvalues come in complex conjugate pairs. Thus, we count the number of imaginary eigenvalue pairs. This is shown in Fig.~\ref{fig:pairs}, where the number of imaginary eigenvalues is predicted well by the Wigner surmise.

Generally, since this method is semi-perturbative, it works well for low $\Delta$, as observed for all 3 lattices in Fig.~\ref{fig:errormaps}. As opposed to the degenerate eigenvalue mechanism, it does not demand that many eigenvalues be degenerate before the non-Hermiticity, which, as discussed previously, is in fact not often the case. Thus it holds in the low $\Delta$ region where the degenerate mode theory does not hold.

This mechanism predicts the $\langle\max\Im E\rangle$ very well for most of the region where it is applicable, with the exception of the honeycomb lattice. In the honeycomb lattice, the percolation threshold is higher, and thus the range of $p$ is closer to it. The unperturbed eigenstates are therefore more localised. Where two localised eigenstates overlap, level repulsion pushes them away in energy. Thus states that are closer in energy are further away in position space and are more weakly coupled by $H_{AH}$, i.e. having a lower $b$ in Eq.~\eqref{eq:pairpush}. This results in an overprediction for the honeycomb lattice only.

Two estimates quoted in Sec.~\ref{sec:dense} follow from these expressions. Since $b$ connects extended states, Eq.~\eqref{eq:sigmab} gives $\sigma_b\approx2\sqrt p/n$, such that a colliding pair cannot grow faster than $\Delta|b|/2$, which is of order $\Delta\sqrt p/n$. Collisions moreover become the rule rather than the exception once the typical coupling $\Delta\sigma_b$ exceeds the mean spacing $t/(n^2\rho_H)$, i.e., for
\begin{equation}\label{eq:crossover}
    \Delta\gtrsim\frac{t}{2\sqrt p\,n\rho_H}\approx\frac{4\sqrt p}{n},
\end{equation}
where the last step takes the mean density of states $1/(8p)$ of a band of width $8p$, and which lies near $\Delta\approx0.1$ for $n=30$.

\subsection{Mean-field mixing}\label{sec:meanfield}
This subsection derives the boundary of the cloud of eigenvalues, Eq.~\eqref{eq:meanfield} of Sec.~\ref{sec:dense}, and its scaling for weak non-Hermiticity.
\begin{figure}
	\includegraphics{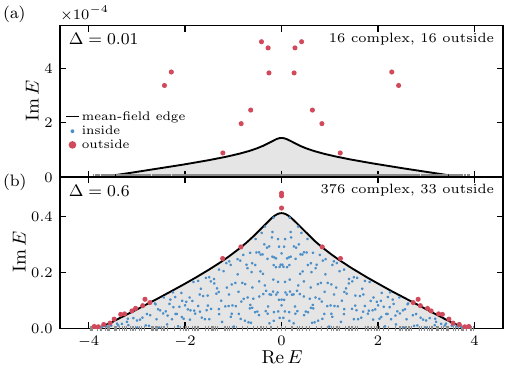}
	\caption{Eigenvalues with $\Im E \geq 0$ of one open $30\times 30$ square lattice at $p = 0.95$ against the mean-field boundary (black line, interior shaded) for (a) $\Delta = 0.01$ and (b) $\Delta = 0.6$. Eigenvalues outside the boundary are shown in red and those inside in blue; real eigenvalues are marked by grey ticks on the axis.}
	\label{fig:meanfield}
\end{figure}
Now, we are ready to discuss the effects of the non-Hermiticity in the mean field limit. Again, let us go into the Bloch basis, which is approximately an eigenbasis of $H_{H}$. 

By essentially the same calculation that led to Eq.~\eqref{eq:dAvar}, we find that the matrix elements of $H_{AH}$ are
\begin{align}
    \langle (H_{AH})_{kk'}\rangle &= 0 \\
    \langle |(H_{AH})_{kk'}|^2\rangle &= \frac{4p}{N_\text{sites}}\left[1 - \frac{\lambda\lambda'}{(4p)^2}\right]\label{eq:varianceB}
\end{align}
where $\lambda \simeq p\varepsilon_k$ and $\lambda'\simeq p\varepsilon_{k'}$ are the corresponding eigenvalues of $H_H$. Thus, we replace the matrix elements of $H_{AH}$ with independent identically distributed Gaussian random variables with this variance. This is the model studied by \cite{hall2022}. We will slightly modify their formulae: Define the effective coupling as
\begin{equation}
    w(x,\lambda_m) = 1 - \frac{x\lambda_m}{t(4p)^2}
\end{equation}
Then, we define $v(x)$ as the solution to the equation
\begin{equation}
    p\Delta^2\int \frac{\rho_H(\lambda)w(x,\lambda)\dd{\lambda}}{(x-t\lambda)^2+v^2}=1
\end{equation}
where $\rho_H$ is the density of states of $H_H$ as defined in Eq.~\eqref{eq:hermdos}. At
\begin{equation}
    \Re E = p\Delta^2 \int \frac{t\lambda\rho_H(\lambda)w(x,\lambda)\dd{\lambda}}{(x-t\lambda)^2+v^2}
\end{equation}
the imaginary part is bounded by
\begin{equation}
    |\Im E| \le 2v(x)
\end{equation}
This equation predicts the envelope of the states very well, and generally bounds most of the states as shown in Fig.~\ref{fig:meanfield}. However, there are rare states that may form due to the graph structure that lead to a large $\max\Im E$. Because the mean field theory fundamentally replaces the Bernoulli-type distribution of the lattice with a continuous distribution, it cannot predict rare states arising from graph topology, and cannot predict these states.

As a result, the mean field theory is always an underprediction where it applies, as shown in Fig.~\ref{fig:errormaps}. It applies at high $\Delta$ due to the nonperturbative nature of this regime: All the eigenvalues colide and split up again, and there are many imaginary eigenvalues, which are best modelled by mean field theory.

For $v$ small compared with the width of the band, the Lorentzian in Eq.~\eqref{eq:meanfield} acts as a delta function, which gives
\begin{equation}\label{eq:weak}
    v(x)\simeq\frac{\pi p\Delta^2}{t}\,\rho_H\!\left(\frac xt\right)w\!\left(x,\frac xt\right).
\end{equation}
The boundary is hence highest where the density of states peaks, i.e., at the centre of the band, and scales as $\Delta^2$, as quoted in Sec.~\ref{sec:dense}.
\end{document}